\documentclass[a4paper,fleqn]{cas-dc}
\usepackage[authoryear]{natbib}

\usepackage{amsmath,amssymb,amsfonts}
\usepackage{graphicx}
\usepackage{textcomp}
\usepackage{xcolor}
\usepackage{colortbl}  
\usepackage{multirow}
\usepackage[ruled,vlined,linesnumbered]{algorithm2e}
\SetArgSty{textit}
\DontPrintSemicolon

\SetCommentSty{algcommentfont}
\SetNlSty{}{}{}

\definecolor{commDB}{RGB}{222,235,247}\definecolor{commDBtext}{RGB}{33,102,172}
\definecolor{commPL}{RGB}{253,232,212}\definecolor{commPLtext}{RGB}{204,102,0}
\definecolor{commSE}{RGB}{234,228,244}\definecolor{commSEtext}{RGB}{106,81,163}
\usepackage{listings}
\usepackage{booktabs}
\usepackage{tabularx}
\usepackage{enumitem}
\usepackage{seqsplit}
\usepackage{xspace}
\usepackage{capt-of}
\usepackage{url}
\usepackage{pgfplots}
\pgfplotsset{compat=1.17}
\usetikzlibrary{positioning,fit,arrows.meta,backgrounds,calc}
\definecolor{predlockblue}{RGB}{0,94,153}
\definecolor{chgblue}{RGB}{0,0,230}

\def\BibTeX{{\rm B\kern-.05em{\sc i\kern-.025em b}\kern-.08em
    T\kern-.1667em\lower.7ex\hbox{E}\kern-.125emX}}

\newtheorem{definition}{Definition}
\newcommand{\sysName}{{\sf PredLock}\xspace}
\newcommand{\boldstart}{\vspace{0.2em}\noindent\textbf}

\lstdefinestyle{javastyle}{
    language=Java,
    basicstyle=\ttfamily\small,
    keywordstyle=\color{blue}\bfseries,
    commentstyle=\color{green!60!black}\itshape,
    stringstyle=\color{red},
    numbers=left,
    numberstyle=\scriptsize\color{gray},
    stepnumber=1,
    numbersep=3pt,
    backgroundcolor=\color{gray!10},
    showspaces=false,
    showstringspaces=false,
    showtabs=false,
    frame=single,
    tabsize=2,
    captionpos=b,
    breaklines=true,
    breakatwhitespace=false,
    escapeinside={(*@}{@*)},
    xleftmargin=11pt,
    xrightmargin=0pt,
    framesep=2pt,
    columns=fixed
}
\lstdefinestyle{xmlstyle}{
    language=XML,
    basicstyle=\ttfamily\scriptsize,
    keywordstyle=\color{blue}\bfseries,
    commentstyle=\color{green!60!black}\itshape,
    stringstyle=\color{red},
    backgroundcolor=\color{gray!5},
    showspaces=false,
    showstringspaces=false,
    showtabs=false,
    frame=single,
    tabsize=2,
    captionpos=b,
    breaklines=true,
    breakatwhitespace=false,
    xleftmargin=2pt,
    xrightmargin=2pt
}
\lstdefinestyle{sqlstyle}{
    language=SQL,
    basicstyle=\ttfamily\scriptsize,
    keywordstyle=\bfseries\color{blue!60!black},
    showstringspaces=false,
    breaklines=true
}

\makeatletter
\ExplSyntaxOn
\RenewDocumentEnvironment { figure } { O{tbp} }
  {
    \__reset_fig:
    \bool_gset_false:N \g_fig_full_bool
    \dim_set:Nn \l_fig_width_dim { \linewidth }
    \csxdef{fps@figure}{#1}
    \cs_set_eq:NN \@makecaption \__make_fig_caption:nn
    \@float{figure}
    \sffamily\small
  }
  { \end@float }
\RenewDocumentEnvironment { figure* } { O{tbp} }
  {
    \__reset_fig:
    \bool_gset_true:N \g_fig_full_bool
    \dim_set:Nn \l_fig_width_dim { \FullWidth }
    \csxdef{fps@figure}{#1}
    \cs_set_eq:NN \@makecaption \__make_fig_caption:nn
    \@dblfloat{figure}
    \sffamily\small
  }
  { \end@dblfloat }
\ExplSyntaxOff
\makeatother

\ExplSyntaxOn
\cs_gset:Npn \__make_fig_caption:nn #1#2
{
  \l_fig_align_tl
  \skip_vertical:N \l_fig_abovecap_skip
  \dim_set:Nn \l_tmpa_dim { \dim_min:nn { \l_fig_width_dim } { \linewidth } }
  \setbox\cascaptionbox=\hbox{ \sffamily\small\textbf{\color{scolor}#1:}\nobreakspace #2 }
  \dim_compare:nNnTF { \box_wd:N \cascaptionbox } < { \l_tmpa_dim }
    { \parbox{ \l_tmpa_dim } { \unskip\ignorespaces\hfil\sffamily\small \textbf{\color{scolor}#1:}\nobreakspace #2\hfil\par } }
    { \parbox{ \l_tmpa_dim } { \rightskip=0pt\unskip\ignorespaces\sffamily\small \textbf{\color{scolor}#1:}\nobreakspace #2\par } }
  \skip_vertical:N \l_fig_belowcap_skip
}
\ExplSyntaxOff

\let\cite\citep 

\shorttitle{\sysName: a Static Code Analysis Framework for Detecting Database Deadlocks in CI/CD Pipelines}
\shortauthors{S. Alsudais and R. AlKhalawi}

\begin{document}
\let\WriteBookmarks\relax
\def\floatpagepagefraction{1}
\def\textpagefraction{.001}

\title [mode = title]{\sysName: a Static Code Analysis Framework for Detecting Database Deadlocks in CI/CD Pipelines}

\author[1]{Sadeem Alsudais}[orcid=0000-0003-3928-690X]
\cormark[1]
\ead{salsudais@ksu.edu.sa}

\author[1]{Rawan AlKhalawi}[]

\affiliation[1]{organization={Software Engineering Department, College of Computer and Information Sciences, King Saud University},
            city={Riyadh},
            country={Saudi Arabia}}

\cortext[1]{Corresponding author}

\newwrite\absfile
\immediate\openout\absfile=\jobname.abs
\immediate\write\absfile{\noexpand This paper presents \textbf{\sysName{}}, a static analysis framework that detects potential database deadlocks in applications built on Object-Relational Mapping (ORM) frameworks. In such applications, deadlocks arise from the interaction between the transaction logic of the application, the SQL that the ORM generates, and the locks that the database acquires, and they are usually detected only at runtime, after a circular wait has formed. Existing approaches either react to deadlocks after deployment or depend on the coverage of unit tests, so untested paths remain unanalyzed. Deciding exactly whether an application can deadlock is undecidable in general, so \textbf{\sysName{}} is designed to report potential deadlocks rather than miss them. It reasons about the transaction semantics of the application, not only the SQL it issues, directly from source code, ORM mappings, and schema metadata, without runtime traces or workload replay. A five-step static extractor reconstructs transaction boundaries and the SQL behind each data-access call, and a deadlock analyzer builds a Statement-Conflict (SC) graph and checks candidate cycles with an SMT solver. The pipeline is containerized and runs in CI/CD workflows. We implemented \textbf{\sysName{}} for Java applications that use Spring and the Java Persistence API (JPA) and evaluated it on three open-source projects (BroadleafCommerce, Shopizer, PublicCMS) and one closed-source industrial monolith from Elm. On the open-source subjects, \textbf{\sysName{}} reported 154 potential deadlocks with 84.4\% precision under serializable isolation, and replaying them on MariaDB reproduced 86.1\% of the BroadleafCommerce reports as real deadlocks. They are mostly row-level lock-upgrade and lock-ordering conflicts that complement the gap-lock deadlocks targeted by prior work. It completes in 46--101 seconds per open-source subject and in under 3 minutes on the Elm monolith, which shows that static deadlock prediction is practical as a CI/CD pre-merge gate. The source code of \sysName is publicly available.
}
\immediate\closeout\absfile


\maketitle

\section{Introduction}
\label{sec:intro}

Modern web applications store their data in relational databases~\cite{issre2021deadlockstudy,weseericde2023}. In enterprise settings, these applications are usually built on Object--Relational Mapping (ORM) frameworks, which lets developers manipulate persistent data as objects, while the framework generates the SQL, maps objects to tables, and manages transactions that are declared in the business tier rather than in the database~\cite{navarro2022transactions}. Figure~\ref{fig:intro-deadlock-right} shows an example of using ORM to express a SQL transaction. When several transactions access shared data concurrently, the database management system (DBMS) coordinates them with locks~\cite{bernstein1987concurrency,gray1993transaction}. A \emph{deadlock} occurs when each transaction in a group waits for a lock that another transaction in the group holds, so none of them can proceed~\cite{coffman1971deadlocks,holt1972deadlock}. The DBMS detects the cycle at runtime and aborts one of the transactions~\cite{ms_deadlock,hawkvldb2025}, which causes failed requests and longer response times~\cite{hawkvldb2025,ms_blocking}. Such deadlocks are common. In a study of 49 real-world deadlocks in web applications, deadlocks on database locks across HTTP requests were the most common and most challenging type~\cite{issre2021deadlockstudy}.

\begin{figure*}[htbp]
\centering
\begin{minipage}[t]{0.49\linewidth}
\centering
\begin{lstlisting}[style=javastyle]
@Transactional
void updateOrderStatusOrm(Long id) {
  Order o = orderRepo.findById(id)
      .orElseThrow();
  o.setStatus("PAID");
  orderRepo.save(o);
}
// Raw SQL
PreparedStatement ps =
    c.prepareStatement(
      "UPDATE Orders SET status=? "
      + "WHERE id=?");
ps.setString(1, "PAID");
ps.setLong(2, id);
ps.executeUpdate();
\end{lstlisting}
\captionof{figure}{The same update with an ORM and with raw SQL.}
\label{fig:intro-deadlock-right}
\end{minipage}
\hfill
\begin{minipage}[t]{0.49\linewidth}
\centering
\begin{lstlisting}[style=javastyle]
@Transactional
void transactionT1(String nameA,
                   String nameB) {
  tableBRepo.updateValueByName(nameB);
  List<TableA> listA =
      tableARepo.findAllByName(nameA);
}
@Transactional
void transactionT2(String nameA,
                   String nameB) {
  tableARepo.updateValueByName(nameA);
  List<TableB> listB =
      tableBRepo.findAllByName(nameB);
}
\end{lstlisting}
\captionof{figure}{Running example. Two transactions access the same tables in opposite orders and can deadlock.}
\label{fig:intro-deadlock-left}
\end{minipage}
\end{figure*}

Fig.~\ref{fig:intro-deadlock-left} shows a typical example, which we use as the running example of this paper. \texttt{transactionT1} updates rows of \texttt{TableB} and then reads \texttt{TableA}, while \texttt{transactionT2} updates \texttt{TableA} and then reads \texttt{TableB}. Neither method contains SQL, and each looks correct in isolation. When the two run concurrently, \texttt{transactionT1} holds exclusive locks on rows of \texttt{TableB} while it waits to read \texttt{TableA}, and \texttt{transactionT2} holds exclusive locks on rows of \texttt{TableA} while it waits to read \texttt{TableB}. The waits form a cycle, and the DBMS must abort one of the two transactions.

Finding such a deadlock before deployment is hard for three reasons, each visible in the running example. \textbf{(C1) The SQL is hidden.} Locks are acquired not only by SQL that developers write but also by statements that the ORM generates from entity mappings, relationships, and fetch strategies~\cite{jpa_review,wang2024adhoc}. In Fig.~\ref{fig:intro-deadlock-left}, the \texttt{UPDATE} and \texttt{SELECT} statements, and therefore the order of the locks, do not appear in the code. Fig.~\ref{fig:intro-deadlock-right} shows a more subtle case, in which a setter call implies an \texttt{UPDATE}. \textbf{(C2) Transaction boundaries are implicit.} Transactions are declared through annotations such as \texttt{@Transactional} and span several service and repository layers, so finding the statements of each transaction requires reasoning across the call graph~\cite{navarro2022transactions,wang2024adhoc,weseericde2023}. \textbf{(C3) Deadlocks depend on interleavings.} The two transactions of the example deadlock only when they run concurrently on overlapping rows. Such contention is rare in test environments, so these deadlocks usually surface only in production~\cite{txsqlsigmod2025,hawkvldb2025,issre2021deadlockstudy}. Moreover, deciding exactly whether a program can reach a deadlock is undecidable in general~\cite{rice1953classes,ramalingam2000undecidable}, so no static detector that always terminates is both \emph{sound}, reporting only deadlocks that can occur, and \emph{complete}, reporting every deadlock that can occur.

Existing approaches do not address all three challenges. Database-level methods~\cite{distributedprevention1993,softcomputing2015,hawkvldb2025,txsqlsigmod2025} detect or resolve deadlocks inside the DBMS at runtime. They are reactive and cannot see transaction boundaries or ORM-generated SQL in the application. Static deadlock detectors from program analysis, such as that of \citet{naik2009deadlock} and Peahen~\cite{peahenfse2022}, reason about locks among threads rather than locks inside the DBMS. Earlier tools for database applications~\cite{redact2013,stepdad2014} require the SQL of each transaction to be extracted manually, which does not scale to ORM code. WeSEER~\cite{weseericde2023} targets ORM-based applications with concolic execution of unit tests, so paths that the tests do not exercise remain unanalyzed, and Augur~\cite{geng2026augur} also relies on observed SQL traces and targets isolation anomalies rather than deadlocks. As a result, no existing technique detects application-level database deadlocks in ORM-based code early and without tests.

We present \sysName, a static analysis framework that detects potential database deadlocks in ORM-based applications before deployment, as a step of the CI/CD pipeline. Its key idea is to reason about the \emph{transaction semantics} of the application, that is, where each transaction begins and ends, how transactions are nested, under which isolation level they run, and which statements they execute in which order and with which locks, rather than about SQL text alone. Its analysis requires no runtime traces, tests, or workload replay, and its reports are attached to the build output, so developers see deadlock risks at pull-request time. This paper makes the following \textbf{contributions}.
\begin{enumerate}[noitemsep, topsep=3pt, leftmargin=1.6em]
    \item We characterize recurring deadlock patterns in ORM-based applications, each reproduced in an ORM-based application and linked to reports in real-world projects, and we formulate application-level deadlock detection as a static analysis problem (Section~\ref{sec:background}).
    \item We design a static, ORM-aware extractor that reconstructs transactions and the SQL they execute, including ORM-generated statements, directly from source code, without executing the application, its tests, or a database. It feeds a deadlock analyzer that adapts WeSEER's statement-level and SMT-based checks to statically extracted transactions (Section~\ref{sec:proposedsystem}).
    \item We package the pipeline as a containerized CI/CD pre-merge gate and evaluate it on three open-source applications and one closed-source industrial application. It reports potential deadlocks in the open-source subjects with 84.4\% precision under serializable isolation, most of which a replay on MariaDB reproduces as real deadlocks, its statement-level check removes 83.9--100\% of the spurious candidates of a table-level baseline, its deadlocks are largely complementary to those published for WeSEER, and it completes in 46--101 seconds per open-source subject and under 3 minutes on the industrial subject (Section~\ref{sec:evaluation}).
\end{enumerate}

\section{Background and Problem Formulation}
\label{sec:background}

This section reviews the concepts that \sysName builds on (Section~\ref{sec:foundational}), describes how ORM code leads to deadlocks in practice (Section~\ref{sec:recurring}), and formulates the problem we solve (Section~\ref{sec:problem}).

\subsection{Foundational Concepts}
\label{sec:foundational}

An \textbf{ORM} framework maps the classes of an application to the tables of a relational database. In Java, this mapping is standardized by JPA and implemented by providers such as Hibernate~\cite{jpa_review}. The ORM generates SQL from entity mappings, relationships, and fetch strategies, so developers cannot easily anticipate the statements that reach the database~\cite{weseericde2023,journals/tse/LiuC23}. Transactions are declared in the business tier, for example with the Spring annotation \texttt{@Transactional}, and managed by the framework~\cite{navarro2022transactions}. Fig.~\ref{fig:intro-deadlock-right} shows how much the ORM hides. Both versions mark an order as paid. In the raw SQL version, the \texttt{UPDATE} and the rows it locks are visible in the code. In the ORM version, \texttt{findById} issues a \texttt{SELECT}, and the change made by \texttt{setStatus} is written by an \texttt{UPDATE} that the ORM generates only when it flushes the persistence context, typically at commit. A statement that takes an exclusive lock is thus implied by a setter call, and an analysis must recover it before it can reason about locks.

We use the standard model of transactions~\cite{bernstein1987concurrency,gray1993transaction}.

\begin{definition}[Database Operation]
\label{def:operation}
Consider a database with a set of data items $\mathcal{I}$. A {\em database operation}, denoted as $o$, is a {\em read} $r(d)$ or a {\em write} $w(d)$ of a data item $d \in \mathcal{I}$. Inserts and deletes count as writes~\cite{bernstein1987concurrency}.
\end{definition}

\begin{definition}[Transaction]
\label{def:transaction}
A {\em transaction}, denoted as $t$, is a sequence of operations $\langle o_1, \dots, o_k \rangle$ that the DBMS executes as one unit of work with the ACID guarantees~\cite{gray1993transaction,bernstein1987concurrency}. We write $o \in t$ when $o$ belongs to $t$.
\end{definition}

\begin{definition}[Conflicting Operations]
\label{def:conflict}
Consider two {\em concurrent} transactions $t_i$ and $t_j$, whose executions overlap in time, and two operations $o_i \in t_i$ and $o_j \in t_j$. Operations $o_i$ and $o_j$ are {\em conflicting} if they access the same data item and at least one of them is a write~\cite{bernstein1987concurrency}.
\end{definition}

In the running example, $T_1$ (\texttt{transactionT1}) writes rows of \texttt{TableB} and then reads rows of \texttt{TableA}, and $T_2$ does the opposite. When the two run concurrently, the write of $T_1$ on \texttt{TableB} conflicts with the read of $T_2$ on \texttt{TableB}, and likewise for \texttt{TableA}.
Lock-based DBMSs, including SQL Server, order conflicting operations with \textbf{locks}~\cite{bernstein1987concurrency,gray1993transaction}. A transaction locks a data item before accessing it, in \emph{shared} (S) mode for a read or \emph{exclusive} (X) mode for a write. Two S locks on the same item are compatible, whereas an X lock is compatible with no other lock~\cite{gray1993transaction,ms_locking_guide}.

\begin{definition}[Lock]
\label{def:lock}
Consider a transaction $t$, a data item $d$, and a mode $m \in \{S, X\}$. A {\em lock}, denoted as $\ell = (d, m, t)$, allows $t$ to access $d$ in mode $m$. A request for $\ell$ is granted only if $m$ is compatible with the modes of all locks that other transactions hold on $d$, and otherwise $t$ waits~\cite{gray1993transaction,bernstein1987concurrency}.
\end{definition}

Locks protect rows, pages, or whole tables. To reduce overhead, SQL Server may replace many row locks of a transaction on one table with a single table lock, after which transactions that touch disjoint rows can block each other~\cite{ms_lock_escalation}.
How long a transaction keeps its locks depends on its \textbf{isolation level}. The ANSI SQL standard defines four levels by the anomalies they prevent, namely dirty reads, non-repeatable reads, and phantoms~\cite{berenson1995critique}. In a lock-based implementation, every level holds X locks until the transaction ends, and the levels differ in how long they hold S locks (Table~\ref{tab:isolation})~\cite{ms_isolation}. ORM frameworks let developers declare the level per transaction. The isolation level is thus an input of a deadlock analysis, since the same code can deadlock under one level but not another.

\begin{table}[htbp]
\centering
\caption{Isolation levels in a lock-based implementation (SQL Server)~\cite{berenson1995critique,ms_isolation}. Exclusive locks are held until the transaction ends at every level.}
\label{tab:isolation}
\renewcommand{\arraystretch}{1.15}
{\fontsize{8}{9.5}\selectfont
\begin{tabularx}{\linewidth}{@{}p{2.05cm}p{2.2cm}X@{}}
\toprule
\textbf{Isolation level} & \textbf{Read anomalies prevented} & \textbf{Shared locks for reads} \\
\midrule
\texttt{READ UNCOMMITTED} & None & Not acquired \\
\addlinespace[1pt]
\texttt{READ COMMITTED} (default) & Dirty reads & Released as soon as the row has been read \\
\addlinespace[1pt]
\texttt{REPEATABLE READ} & Dirty and non-repeatable reads & Held until the transaction ends \\
\addlinespace[1pt]
\texttt{SERIALIZABLE} & Dirty and non-repeatable reads, phantoms & Held until the transaction ends, plus key-range locks over the search conditions of each statement \\
\bottomrule
\end{tabularx}
}
\end{table}

\begin{figure}[htbp]
\centering
\includegraphics[width=\linewidth]{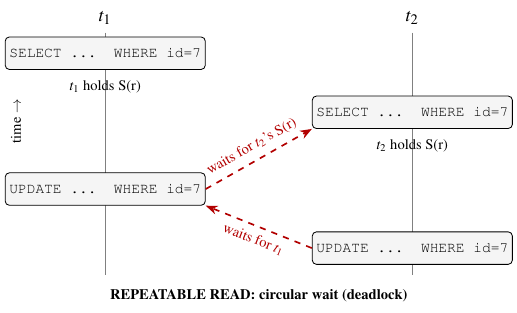} 
\caption{Read-then-update on row $r$. Shared locks are held until commit under \texttt{REPEATABLE READ} but released after each \texttt{SELECT} under \texttt{READ COMMITTED}.}
\label{fig:isolation}
\end{figure}

Fig.~\ref{fig:isolation} shows two transactions that read and then update the same \texttt{product} row $r$. Under \texttt{REPEATABLE READ}, both still hold their S locks on $r$ when they issue the \texttt{UPDATE}, so each X request waits for the other transaction and neither can proceed. Under \texttt{READ COMMITTED}, the S locks are released right after each read, so the first \texttt{UPDATE} proceeds and the second only waits until the first transaction commits.

A transaction whose request waits for a held lock is \emph{blocked}. Blocking is a normal part of concurrency control, and the waits between transactions form the wait-for graph~\cite{ms_blocking,holt1972deadlock}.

\begin{definition}[Wait-For Graph]
\label{def:waitfor}
Consider a set of concurrent transactions $\mathcal{T}$. The {\em wait-for graph} of $\mathcal{T}$, denoted as $G_{\mathcal{T}} = (\mathcal{T}, E)$, has an edge $t_i \rightarrow t_j$ if and only if $t_i$ waits for a lock on a data item $d$ because $t_j$ holds a lock on $d$ in an incompatible mode~\cite{holt1972deadlock,bernstein1987concurrency}.
\end{definition}

\begin{definition}[Deadlock]
\label{def:deadlock}
Consider a set of concurrent transactions $\mathcal{T}$. A {\em deadlock}, denoted as $D$, is a set of transactions $\{t_1, \dots, t_n\} \subseteq \mathcal{T}$, $n \ge 2$, such that $t_1 \rightarrow t_2 \rightarrow \dots \rightarrow t_n \rightarrow t_1$ is a cycle in $G_{\mathcal{T}}$~\cite{coffman1971deadlocks,holt1972deadlock}.
\end{definition}

\begin{figure}[htbp]
\centering
\includegraphics[width=0.55\linewidth]{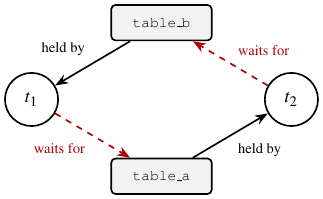} 
\caption{The deadlock $t_1 \rightarrow$ \texttt{table\_a} $\rightarrow t_2 \rightarrow$ \texttt{table\_b} $\rightarrow t_1$ of the running example.}
\label{fig:waitfor}
\end{figure}

A deadlock requires four conditions, namely mutual exclusion, hold-and-wait, no preemption, and circular wait~\cite{coffman1971deadlocks}. Lock-based DBMSs satisfy the first three by design, so the order in which concurrent transactions acquire conflicting locks decides whether a cycle forms. The DBMS detects such a cycle at runtime and rolls back a victim~\cite{ms_deadlock}. The mutual wait in Fig.~\ref{fig:isolation} under \texttt{REPEATABLE READ} is a \emph{lock-upgrade} deadlock on a single row, whereas the single wait under \texttt{READ COMMITTED} is only blocking. The running example is a \emph{lock-ordering} deadlock, in which the two transactions lock different tables in opposite orders, and its wait-for graph contains the cycle $T_1 \rightarrow T_2 \rightarrow T_1$ (Fig.~\ref{fig:waitfor}). \sysName targets both classes.

\textbf{Static analysis} reasons about the possible executions of a program without running it, so it can find concurrency defects such as deadlocks before deployment~\cite{naik2009deadlock,peahenfse2022}, and it is commonly run in CI pipelines on every change~\cite{conf/msr/ZampettiSOCP17}. Because it over-approximates the executions, it can report infeasible cycles. Satisfiability Modulo Theories (SMT) solvers such as Z3~\cite{z3-paper} decide whether a formula over theories such as integers and bit-vectors is satisfiable, and static detectors use them to discard cycles whose path conditions cannot hold together~\cite{peahenfse2022,smt2020fast}. WeSEER applies this idea to database deadlocks by encoding the conditions under which SQL statements of different transactions access the same rows but on test cases~\cite{weseericde2023}.

\subsection{Deadlock Patterns in ORM-Based Applications}
\label{sec:recurring}

ORM frameworks add SQL, and therefore locks, that developers do not write. Relationships and fetch strategies add joins, lazy loading defers statements until an attribute is accessed, and the persistence context postpones updates until flush time~\cite{weseericde2023,jpa_review}. To see how these behaviors lead to deadlocks, we reproduced four recurring patterns in a Spring Boot and JPA application on SQL Server and linked each to a report in a real project. SQL Server deadlock graphs confirmed P1--P3. P4 is timing-sensitive and does not manifest in every run, although the ORM behavior behind it is reproducible.
\begin{itemize}[noitemsep, topsep=3pt, leftmargin=1.2em]
    \item \textbf{P1, long-lived transaction.} A transactional method performs slow work, such as an external API call, a file operation, or a long computation, after it has written data. Its X locks are held during the whole call, so concurrent transactions on the same rows queue behind it and can close a cycle~\cite{dify-issue}.
    \item \textbf{P2, inconsistent access order.} This is the classic lock-ordering deadlock of the running example. Each transaction is correct on its own, but two transactions write one table and then read another in opposite orders, so each holds the X lock that the other needs. The order follows the sequence of repository calls, often spread across several service methods, which makes it hard to see by inspection~\cite{relstorage-issue}.
    \item \textbf{P3, bulk delete-then-insert.} A transaction replaces a set of rows by deleting and re-inserting them, for example with \texttt{deleteBy\ldots} followed by \texttt{saveAll}. The deletes take U and X locks on many data and index pages, and concurrent instances acquire these pages in different orders, so the cycles can involve more than two transactions or parallel query threads~\cite{jobrunr-issue,nodemssql-issue}.
    \item \textbf{P4, hidden ORM join.} Here the locked table does not appear in the method at all. In Listing~\ref{lst:case4-code}, \texttt{findByEntityBId} filters \texttt{EntityA} by the identifier of a lazily mapped \texttt{EntityB}, yet the generated SQL joins \texttt{entity\_b}. The query therefore locks \texttt{entity\_b} and conflicts with any transaction that updates \texttt{EntityB} and then accesses \texttt{entity\_a}, a join behavior~\cite{hibernate-jira-hhh12895}.
\end{itemize}

\begin{lstlisting}[float=htbp, style=javastyle, caption={\centering Pattern P4. A derived query triggers a hidden join to \texttt{entity\_b} and conflicts with a concurrent update.}, label={lst:case4-code}]
@ManyToOne(fetch = FetchType.LAZY)
private EntityB entityB; // in EntityA

List<EntityA> findByEntityBId(Long bId);
// Generated SQL:
//  SELECT a.* FROM entity_a a
//  JOIN entity_b b
//    ON a.entity_b_id = b.id
//  WHERE b.id = ?  <-- locks entity_b
@Transactional
List<EntityA> getEntitiesA(Long id) {
  return entityARepo.findByEntityBId(id);
}
@Transactional
void updateEntityB(Long id) {
  EntityB b = entityBRepo.findById(id)
      .get();
  b.setStatus("UPDATED");
  entityBRepo.save(b); // waits
}
\end{lstlisting}

In all four patterns, the deadlock is decided by which statements run inside which transactions and in which order. This information is present in the source code and ORM mappings, but hidden from the developer.

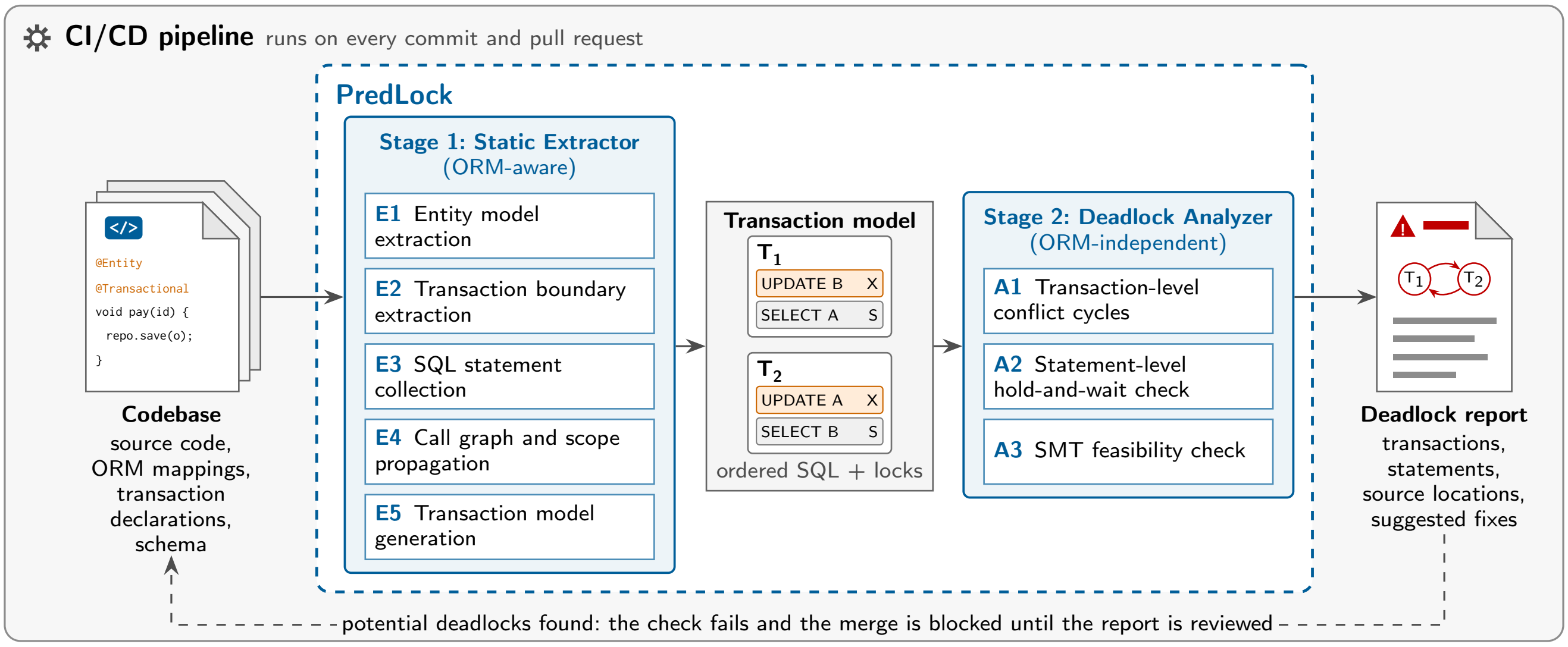
\begin{figure*}[htbp]
\centering
\pgfdeclarelayer{bottom}\pgfdeclarelayer{middle}\pgfsetlayers{bottom,middle,background,main}
\begin{tikzpicture}[
  font=\sffamily\scriptsize,
  every node/.append style={execute at begin node={\hyphenpenalty=10000\exhyphenpenalty=10000}},
  >={Stealth[length=2.2mm]},
  arrow/.style={->, draw=black!70, line width=0.6pt},
  pstep/.style={draw=predlockblue!70, fill=white, line width=0.5pt,
               text width=3.0cm, minimum height=0.72cm, align=left, inner sep=3pt},
  group/.style={draw=predlockblue, fill=predlockblue!7, line width=0.7pt,
                rounded corners=2pt, inner sep=4pt},
  gtitle/.style={align=center, text=predlockblue, inner sep=1pt, text width=3.3cm},
  small label/.style={font=\sffamily\scriptsize, inner sep=1.5pt},
  doclabel/.style={align=center, text width=2.2cm, inner sep=1pt},
  page/.style={draw=black!60, fill=white, line width=0.5pt},
  code/.style={font=\ttfamily\fontsize{5}{6}\selectfont, inner sep=0pt, anchor=west},
  chipX/.style={draw=orange!80!black, fill=orange!15, font=\sffamily\fontsize{5.5}{6.5}\selectfont,
                inner sep=1.5pt, text width=1.3cm, align=left, minimum height=0.3cm, rounded corners=1pt},
  chipS/.style={draw=black!50, fill=black!6, font=\sffamily\fontsize{5.5}{6.5}\selectfont,
                inner sep=1.5pt, text width=1.3cm, align=left, minimum height=0.3cm, rounded corners=1pt},
  txcard/.style={draw=black!55, fill=white, line width=0.5pt, rounded corners=1.5pt, inner sep=2.5pt},
]

\node[pstep] (e3) {\textcolor{predlockblue}{\textbf{E3}}\enspace SQL statement collection};
\node[pstep, above=0.1cm of e3] (e2) {\textcolor{predlockblue}{\textbf{E2}}\enspace Transaction boundary extraction};
\node[pstep, above=0.1cm of e2] (e1) {\textcolor{predlockblue}{\textbf{E1}}\enspace Entity model extraction};
\node[pstep, below=0.1cm of e3] (e4) {\textcolor{predlockblue}{\textbf{E4}}\enspace Call graph and scope propagation};
\node[pstep, below=0.1cm of e4] (e5) {\textcolor{predlockblue}{\textbf{E5}}\enspace Transaction model generation};
\node[gtitle, above=0.1cm of e1] (exttitle) {\textbf{Stage 1: Static Extractor}\\ (ORM-aware)};
\begin{scope}[on background layer]
  \node[group, fit=(exttitle)(e1)(e5)] (ext) {};
\end{scope}

\coordinate (tmC) at ($(ext.east)+(1.6cm,0)$);
\node[txcard, anchor=south] (t1card) at ($(tmC)+(0,0.08)$) {%
  \begin{tikzpicture}[baseline]
    \node[font=\sffamily\bfseries\scriptsize, anchor=west, inner sep=0pt] at (0,0.62) {T\textsubscript{1}};
    \node[chipX, anchor=west] at (0,0.3) {UPDATE B \hfill X};
    \node[chipS, anchor=west] at (0,-0.05) {SELECT A \hfill S};
  \end{tikzpicture}};
\node[txcard, anchor=north] (t2card) at ($(tmC)+(0,-0.08)$) {%
  \begin{tikzpicture}[baseline]
    \node[font=\sffamily\bfseries\scriptsize, anchor=west, inner sep=0pt] at (0,0.62) {T\textsubscript{2}};
    \node[chipX, anchor=west] at (0,0.3) {UPDATE A \hfill X};
    \node[chipS, anchor=west] at (0,-0.05) {SELECT B \hfill S};
  \end{tikzpicture}};
\node[font=\sffamily\bfseries\scriptsize, above=0.08cm of t1card, align=center, inner sep=0pt] (tmtitle)
  {Transaction model};
\node[font=\sffamily\scriptsize, below=0.08cm of t2card, inner sep=0pt, text=black!70] (tmnote)
  {ordered SQL + locks};
\begin{scope}[on background layer]
  \node[draw=black!60, fill=black!4, line width=0.5pt, inner sep=3pt, fit=(tmtitle)(t1card)(t2card)(tmnote)] (tm) {};
\end{scope}

\node[pstep, right=0.55cm of tm.east |- e3, anchor=west] (a2) {\textcolor{predlockblue}{\textbf{A2}}\enspace Statement-level hold-and-wait check};
\node[pstep, above=0.1cm of a2] (a1) {\textcolor{predlockblue}{\textbf{A1}}\enspace Transaction-level conflict cycles};
\node[pstep, below=0.1cm of a2] (a3) {\textcolor{predlockblue}{\textbf{A3}}\enspace SMT feasibility check};
\node[gtitle, above=0.1cm of a1] (anatitle) {\textbf{Stage 2: Deadlock Analyzer}\\ (ORM-independent)};
\begin{scope}[on background layer]
  \node[group, fit=(anatitle)(a1)(a3)] (ana) {};
\end{scope}

\node[inner sep=0pt, above=0.12cm of ext.north west, anchor=south west, xshift=-0.1cm]
  (pltitle) {\textcolor{predlockblue}{\textbf{\small PredLock}}};
\begin{pgfonlayer}{middle}
  \node[draw=predlockblue, dashed, line width=0.9pt, rounded corners=4pt, inner sep=0.2cm,
        fill=white, fit=(pltitle)(ext)(tm)(ana)] (pl) {};
\end{pgfonlayer}

\coordinate (inC) at ($(pl.west)+(-1.6cm,0.35cm)$);
\begin{scope}[shift={($(inC)+(-0.95cm,-1.05cm)$)}]
  \draw[page, fill=black!8] (0.24,0.24) -- (0.24,2.34) -- (1.54,2.34) -- (1.94,1.94) -- (1.94,0.24) -- cycle;
  \draw[page, fill=black!4] (0.12,0.12) -- (0.12,2.22) -- (1.42,2.22) -- (1.82,1.82) -- (1.82,0.12) -- cycle;
  \draw[page] (0,0) -- (0,2.1) -- (1.3,2.1) -- (1.7,1.7) -- (1.7,0) -- cycle;
  \draw[page, fill=black!10] (1.3,2.1) -- (1.3,1.7) -- (1.7,1.7) -- cycle;
  \node[fill=predlockblue, text=white, font=\ttfamily\bfseries\scriptsize, rounded corners=1.5pt,
        inner sep=1.5pt] at (0.42,1.82) {</>};
  \node[code, text=orange!80!black] at (0.1,1.42) {@Entity};
  \node[code, text=orange!80!black] at (0.1,1.15) {@Transactional};
  \node[code] at (0.1,0.88) {void pay(id) \{};
  \node[code] at (0.22,0.61) {repo.save(o);};
  \node[code] at (0.1,0.34) {\}};
  \coordinate (inE) at (1.94,1.05);
  \coordinate (inS) at (0.95,0);
\end{scope}
\node[doclabel, below=0.12cm of inS] (inlabel) {\textbf{Codebase}\\[1pt] source code, ORM mappings, transaction declarations, schema};

\coordinate (outC) at ($(pl.east)+(1.45cm,0.35cm)$);
\begin{scope}[shift={($(outC)+(-0.75cm,-1.05cm)$)}]
  \draw[page] (0,0) -- (0,2.1) -- (1.1,2.1) -- (1.5,1.7) -- (1.5,0) -- cycle;
  \draw[page, fill=black!10] (1.1,2.1) -- (1.1,1.7) -- (1.5,1.7) -- cycle;
  \fill[red!75!black] (0.15,1.72) -- (0.43,1.72) -- (0.29,1.97) -- cycle;
  \node[text=white, font=\sffamily\bfseries\tiny, inner sep=0pt] at (0.29,1.8) {!};
  \fill[red!75!black] (0.52,1.8) rectangle ++(0.5,0.09);
  \node[circle, draw=red!75!black, line width=0.5pt, inner sep=0.6pt, font=\sffamily\tiny] (t1) at (0.42,1.25) {T\textsubscript{1}};
  \node[circle, draw=red!75!black, line width=0.5pt, inner sep=0.6pt, font=\sffamily\tiny] (t2) at (1.08,1.25) {T\textsubscript{2}};
  \draw[->, >={Stealth[length=1.2mm]}, red!75!black, line width=0.5pt] (t1) to[bend left=35] (t2);
  \draw[->, >={Stealth[length=1.2mm]}, red!75!black, line width=0.5pt] (t2) to[bend left=35] (t1);
  \foreach \y/\l in {0.75/1.15, 0.55/0.9, 0.35/1.05, 0.15/0.7}
    \fill[black!45] (0.18,\y) rectangle ++(\l,0.07);
  \coordinate (outW) at (0,1.05);
  \coordinate (outS) at (0.75,0);
\end{scope}
\node[doclabel, below=0.12cm of outS] (outlabel) {\textbf{Deadlock report}\\[1pt] transactions, statements, source locations, suggested fixes};

\draw[arrow] (inE) -- (inE -| ext.west);
\draw[arrow] (ext.east |- tm.west) -- (tm.west);
\draw[arrow] (tm.east) -- (tm.east -| ana.west);
\draw[arrow] (ana.east |- outW) -- (outW);

\coordinate (low) at ($(pl.south)+(0,-0.35)$);
\draw[arrow, dashed] (outlabel.south) -- (outlabel.south |- low) -- node[fill=black!3, small label, pos=0.5]
  {potential deadlocks found: the check fails and the merge is blocked until the report is reviewed}
  (inlabel.south |- low) -- (inlabel.south);

\node[inner sep=0pt, anchor=south west] (citext) at ($(inlabel.west |- pl.north)+(-0.05cm,0.12cm)$)
  {\textbf{\small CI/CD pipeline}\enspace\textcolor{black!70}{runs on every commit and pull request}};
\node[left=0.12cm of citext, inner sep=0pt] (gear) {%
  \tikz[baseline]{\draw[black!70, line width=0.9pt, fill=white] (0,0) circle (0.075);
    \foreach \a in {0,45,...,315} \draw[black!70, line width=1.3pt] (\a:0.09) -- (\a:0.15);}};
\begin{pgfonlayer}{bottom}
  \node[draw=black!45, fill=black!3, line width=0.6pt, rounded corners=5pt, inner sep=0.18cm,
        fit=(gear)(citext)(pl)(inlabel)(outlabel)(low)] (ci) {};
\end{pgfonlayer}
\end{tikzpicture}
\caption{Overview of \sysName. On each commit or pull request, the static extractor (E1--E5) builds a framework-independent transaction model from the source code, and the deadlock analyzer (A1--A3) searches it for circular lock waits. The report is attached to the build, and a non-zero exit status blocks the merge.}
\label{fig:predlock_concept_arch}
\end{figure*}

\subsection{Problem Formulation}
\label{sec:problem}

Let $A$ be an ORM-based application, given by its source code, its ORM mappings, its transaction declarations with their attributes (propagation and isolation level), and its database schema. Let $\mathcal{T}$ be the transactions that $A$ can start, one for each transactional entry point. We abstract each $t \in \mathcal{T}$ as the ordered sequence of SQL statements $\langle s_1, \dots, s_k \rangle$ that it may execute, including the statements that the ORM generates. Each statement has a table, an operation type, a predicate, a lock mode, and an execution condition.

\begin{definition}[Potential Deadlock]
\label{def:potential}
Consider an ORM-based application $A$ and its transactions $\mathcal{T}$. A {\em potential deadlock} of $A$, denoted as $D$, is a set $D \subseteq \mathcal{T}$, $|D| \ge 2$, with an interleaving of their statements in which (i)~every $t_i \in D$ holds a lock acquired by an earlier statement and requests, in a later statement, a lock that is incompatible with a lock held by another transaction in $D$, (ii)~the wait-for graph of $D$ contains a cycle through all of $D$ (Definition~\ref{def:deadlock}), and (iii)~the predicates and execution conditions of all involved statements can hold together.
\end{definition}

Given $A$, the \textbf{problem} is to find, without executing $A$, the set $\mathcal{D}$ of its potential deadlocks and to report each $D \in \mathcal{D}$ with its transactions, conflicting statements, tables, and source locations. In a CI/CD pipeline, a change passes the check if $\mathcal{D} = \emptyset$ and fails it otherwise.

This problem cannot be solved exactly. By Rice's theorem, every non-trivial property of the runtime behavior of programs is undecidable~\cite{rice1953classes}, and for concurrent programs even simple analyses that are precise about synchronization are undecidable~\cite{ramalingam2000undecidable}. Any terminating analysis must therefore report some deadlocks that cannot occur, miss some that can, or answer ``unknown''. \sysName gives up soundness in favor of completeness within its model. It over-approximates which statements may conflict, so a deadlock-prone change is flagged rather than merged. It can still miss deadlocks outside its model, such as gap-lock deadlocks and transactions it cannot identify statically. A report is thus a warning about a locking hazard that the code permits, which a developer confirms or dismisses, not a deadlock observed at runtime. We focus on row-level lock-upgrade and lock-ordering deadlocks on existing rows, and we treat key-range conflicts between a range read and an insert conservatively. Deadlocks that depend on runtime data, such as gap locks are outside the scope of a purely static analysis.

\section{\sysName Overview}
\label{sec:proposedsystem}

This section presents the design of \sysName. We trace the running example of Fig.~\ref{fig:intro-deadlock-left} through every step.

\subsection{Workflow}
\label{sec:overview}

\sysName solves the problem of Section~\ref{sec:problem} in two stages connected by a framework-independent \emph{transaction model} (Fig.~\ref{fig:predlock_concept_arch}). The \emph{extraction} stage is ORM-aware. It reads the source code and produces the model, a list of transactions, each with its attributes and the ordered SQL statements it may execute. The \emph{analysis} stage is ORM-independent. It searches the model for transactions whose lock orders can form a circular wait. Supporting another ORM framework or language therefore only requires a new extractor. \sysName runs on each commit or pull request in the CI/CD pipeline, without running the application, its tests, or a database.

\subsection{Static Extraction}
\label{sec:extraction}

Algorithm~\ref{alg:extraction} builds the transaction model in five steps (E1--E5), which address challenges C1 and C2. We describe each step with the lines that implement it and its result on the running example.

\begin{algorithm}[htbp]
\caption{Static extraction of the transaction model of an ORM-based application}
\label{alg:extraction}
\KwIn{Source code $S$ of an ORM-based application}
\KwOut{Transaction model $M$}
$\mathcal{E} \gets$ entity model of $S$ \tcp*[r]{Step E1}\label{alg:e1}
$P \gets$ transactional entry points of $S$ \tcp*[r]{Step E2}\label{alg:e2}
\ForEach{entry point $p \in P$}{
  $\mathit{attr}(p) \gets$ propagation, isolation level, and read-only flag of $p$\;\label{alg:e2-attr}
  \If{$p$ is called from its own class}{
    mark $p$ as self-invoked\;\label{alg:e2-self}
  }
}
\ForEach(\tcp*[f]{Step E3}){repository method $q$ in $S$}{\label{alg:e3}
  $\Sigma(q) \gets$ statements of $q$, resolved against $\mathcal{E}$\;\label{alg:e3-parse}
  add to $\Sigma(q)$ the statements that the ORM issues implicitly\;\label{alg:e3-implicit}
}
$G \gets$ call graph of $S$ \tcp*[r]{Step E4}\label{alg:e4}
$M \gets \emptyset$\;
\ForEach{entry point $p \in P$}{
  $\mathit{seq}(p) \gets$ statements $\Sigma(q)$ of the repository methods $q$ reachable from $p$ in $G$, in call order, visiting each method once\;\label{alg:e4-seq}
  add $(p, \mathit{attr}(p), \mathit{seq}(p))$ to $M$ \tcp*[r]{Step E5}\label{alg:e5}
}
\Return{$M$}
\end{algorithm}

\boldstart{Step E1 (entity model).}
Line~\ref{alg:e1} scans the entity classes and builds the entity model $\mathcal{E}$, which records the table, columns, and identifier of each entity, and the kind, owning side, join column, and fetch strategy of each relationship. The model is needed to translate repository calls into SQL and to predict ORM-generated statements, such as the join of pattern~P4. In the running example, $\mathcal{E}$ maps the entities \texttt{TableA} and \texttt{TableB} to their tables and columns.

\boldstart{Step E2 (transaction boundaries).}
Line~\ref{alg:e2} finds the transactional entry points $P$ from the transaction annotations on methods and classes. For each entry point, Line~\ref{alg:e2-attr} records the attributes that affect locking, namely propagation, isolation level, and the read-only flag. Line~\ref{alg:e2-self} marks self-invocations, in which a transactional method is called from its own class and therefore bypasses the framework proxy that opens the transaction. In the running example, $P$ contains \texttt{transactionT1} and \texttt{transactionT2}, which we denote $T_1$ and $T_2$, both with the default propagation and isolation level.

\boldstart{Step E3 (SQL statements).}
Lines~\ref{alg:e3}--\ref{alg:e3-implicit} translate every repository method $q$ into a set $\Sigma(q)$ of SQL statement templates. Line~\ref{alg:e3-parse} handles native SQL, queries in the ORM's query language, which are resolved against $\mathcal{E}$, and derived query methods, whose names (e.g., \texttt{findAllByName}) are parsed into a table, an operation, and a predicate. Line~\ref{alg:e3-implicit} adds the statements that the ORM issues implicitly, such as the \texttt{SELECT} that loads an entity before a save merges it and the \texttt{UPDATE} issued at flush time. A save of an entity created in the same method, with \texttt{new} or a factory method, becomes a single \texttt{INSERT} instead, since no existing row is loaded. Each statement is annotated with its table, operation, predicate columns, and lock mode. In the running example, \texttt{updateValueByName} yields an \texttt{UPDATE} with a predicate on \texttt{name}, which needs an X lock, and \texttt{findAllByName} yields a \texttt{SELECT} on \texttt{name}, which needs an S lock.

\boldstart{Step E4 (call graph and propagation).}
Line~\ref{alg:e4} builds a call graph $G$ from the abstract syntax tree by following method invocations from service classes to repository interfaces, to DAO classes that access the persistence context directly, and to superclass methods. Line~\ref{alg:e4-seq} then propagates these statements along $G$ into the entry points. The propagation is a depth-first traversal from $p$ that follows the call sites of each method in source order and visits each method at most once. A call inside a loop therefore contributes its statements once, and the calls in both branches of a conditional are all included, which over-approximates any single execution. A self-invocation is followed like any other call, so the called method's statements join the caller's transaction, as at runtime when the proxy is bypassed. The called method is also analyzed as an entry point. In the running example, $\mathit{seq}(T_1) = \langle$\texttt{UPDATE TableB}, \texttt{SELECT TableA}$\rangle$ and $\mathit{seq}(T_2) = \langle$\texttt{UPDATE TableA}, \texttt{SELECT TableB}$\rangle$.

\boldstart{Step E5 (transaction model).}
Line~\ref{alg:e5} adds each transaction, with its attributes and statement sequence, to the model $M$, which is serialized for the analyzer. For each statement, $M$ keeps the source method and line, so that reports can point developers to the code. In the running example, $M$ contains $T_1$ and $T_2$ with the sequences above.

\subsection{Deadlock Analysis}
\label{sec:analysisdesign}

The analyzer adopts the three verification steps (A1--A3) of WeSEER~\cite{weseericde2023}, applied to statically extracted transactions instead of concolic traces. Each step refines the previous candidates.

\boldstart{Step A1 (transaction-level cycles).}
The analyzer builds a graph whose nodes are transactions and the edges connect transactions that issue conflicting statements on the same table, and it enumerates the cycles of up to two transactions. Because a transactional method can run concurrently with itself, every transaction is also paired with a second instance of itself. Every potential deadlock corresponds to such a cycle, but many cycles are spurious because they ignore the order of statements. In the running example, $T_1$ and $T_2$ conflict on both tables, which gives the cycle $T_1 \leftrightarrow T_2$.

\boldstart{Step A2 (statement-level hold-and-wait).}
For each candidate, the analyzer builds a statement conflict (SC) graph over the statements of the participating transactions, which combines the program order within each transaction with conflict edges across transactions. It keeps a candidate only if, in every participating transaction, a lock acquired by an earlier statement is still held when a later statement requests a lock that conflicts with another participant. How long a lock is held depends on the isolation level (Table~\ref{tab:isolation}). The analyzer currently models \texttt{SERIALIZABLE}, the level under which WeSEER's deadlocks were also reported~\cite{weseericde2023}, so every lock, including the S lock of a read, is held until the transaction ends. Step~E2 already records the isolation level of each transaction, and using it would let the analyzer drop cycles that rely on a held S lock under \texttt{READ COMMITTED}, such as the lock-upgrade cycle of Fig.~\ref{fig:isolation}. The check is structural. It reasons about statement order and lock modes, not about the rows touched at runtime, which causes the false positives discussed in Section~\ref{sec:discussion}. In the running example, each transaction holds the X lock of its \texttt{UPDATE} while its \texttt{SELECT} requests an S lock on the table the other updated, so the candidate is kept.

\boldstart{Step A3 (SMT feasibility).}
Each remaining cycle is encoded as an SMT formula over the statement parameters, which conjoins the predicates under which the conflicting statements touch the same rows with the conditions under which each statement executes. Unsatisfiable cycles are discarded, and satisfiable ones are reported. Like WeSEER on the path where queries return existing rows (\emph{isEmpty}~=~false), \sysName models row locks on existing rows and conservatively treats a range read and an insert into the same table as conflicting. In the running example, the predicates on \texttt{name} can match the same rows, so the formula is satisfiable and the deadlock is reported. How many cycles this step discards depends on the path conditions that the extractor derives. The current extractor derives only simple bounds on parameters, so the step confirmed every cycle in our evaluation (Section~\ref{sec:results-baselines}). We keep it in the framework so that richer path conditions can sharpen the analysis without changing the other steps.

\boldstart{Complexity.} Steps E1--E3 make one pass over the entity classes, transactional methods, and repository methods, apart from parsing each query. Step E4 builds the call graph $G = (V, E)$ in linear time, and the propagation takes $O(|P| \cdot (|V| + |E|))$ time, since the traversal visits each method at most once per entry point instead of expanding every call path. Step~A1 examines $O(|P|^2)$ pairs, and Step~A2 is polynomial in the number of statements of a candidate. Only Step~A3 is exponential in the worst case, because satisfiability over integers and bit-vectors is NP-complete, but each formula encodes a single candidate cycle and is small. The end-to-end runtimes are 46--158 seconds (Section~\ref{sec:results-runtime}).

\subsection{Reporting and CI/CD Integration}
\label{sec:reporting}

Each report lists the participating transactions, the cycle of conflicting statements with their tables and lock modes, and the source method and line of every statement. \sysName produces a machine-readable report for tools and a human-readable report that adds a suggested fix for each deadlock. It returns a non-zero exit status when it finds potential deadlocks, so the pipeline can block the merge until the findings are reviewed.

\section{Experimental Evaluation}
\label{sec:evaluation}

We implemented \sysName as a containerized CI/CD tool and evaluated it on three open-source applications and one closed-source industrial application. The evaluation answers five questions.
\begin{itemize}[noitemsep, topsep=3pt, leftmargin=2.4em]
    \item[\textbf{EQ1}] How many deadlocks does \sysName report on real applications, and how precise are they?
    \item[\textbf{EQ2}] How much do its statement-level and SMT checks improve over simpler static baselines?
    \item[\textbf{EQ3}] How do its deadlocks compare with those of WeSEER~\cite{weseericde2023} on the same benchmarks?
    \item[\textbf{EQ4}] How does it behave on a large industrial codebase?
    \item[\textbf{EQ5}] Is it fast enough to serve as a CI/CD gate?
\end{itemize}

\subsection{Implementation}
\label{sec:impl}

\sysName consists of two containerized components, an \textbf{extractor} for Spring Boot and JPA projects and a \textbf{deadlock analyzer}, which exchange the transaction model as JSON. Both are publicly available as Docker images (\url{docker.io/rawanalkhalawi/predlock-extractor:v1.4} and \url{docker.io/rawanalkhalawi/deadlock-analyzer:v1.2}, the versions used in this section), with source code at \url{https://github.com/RawanAlKhalawi/predlock-extractor} and \url{https://github.com/RawanAlKhalawi/deadlock-analyzer}. The playground repository~\cite{playground} contains a ready-to-run CI workflow that applies them.

Each step of the extractor builds on established open-source tools. Step~E1 reads JPA entity annotations (e.g., \texttt{@Entity}, \texttt{@OneToMany}, and \texttt{FetchType}) with HBSniff\footnote{\url{https://github.com/HBSniff/HBSniff}}. Step~E2 extracts \texttt{@Transactional} entry points, their attributes, and self-invocations with SpringSentinel\footnote{\url{https://github.com/pagano-antonio/SpringSentinel}}. Step~E3 parses native SQL with JSqlParser\footnote{\url{https://github.com/JSQLParser/JSqlParser}}, validates JPQL and HQL queries with Hibernate's query validator\footnote{\url{https://github.com/hibernate/query-validator}}, and resolves derived query methods with the PartTree mechanism of Spring Data\footnote{\url{https://github.com/spring-projects/spring-data-commons}}. Step~E4 builds the call graph with JavaParser\footnote{\url{https://github.com/javaparser/javaparser}}, from \texttt{@Service} classes toward \texttt{@Repository} interfaces, DAO classes that use the Hibernate \texttt{Session} or the JPA \texttt{EntityManager}, and superclasses, without bytecode instrumentation, tracing, or reflection. Step~E5 serializes the model with Jackson\footnote{\url{https://github.com/FasterXML/jackson-databind}}. The analyzer reuses WeSEER's SC-graph and Z3~\cite{z3-paper} check for the \emph{isEmpty}~=~false path and emits JSON and HTML reports.

\begin{figure*}[htbp]
  \centering
  \includegraphics[width=0.72\textwidth]{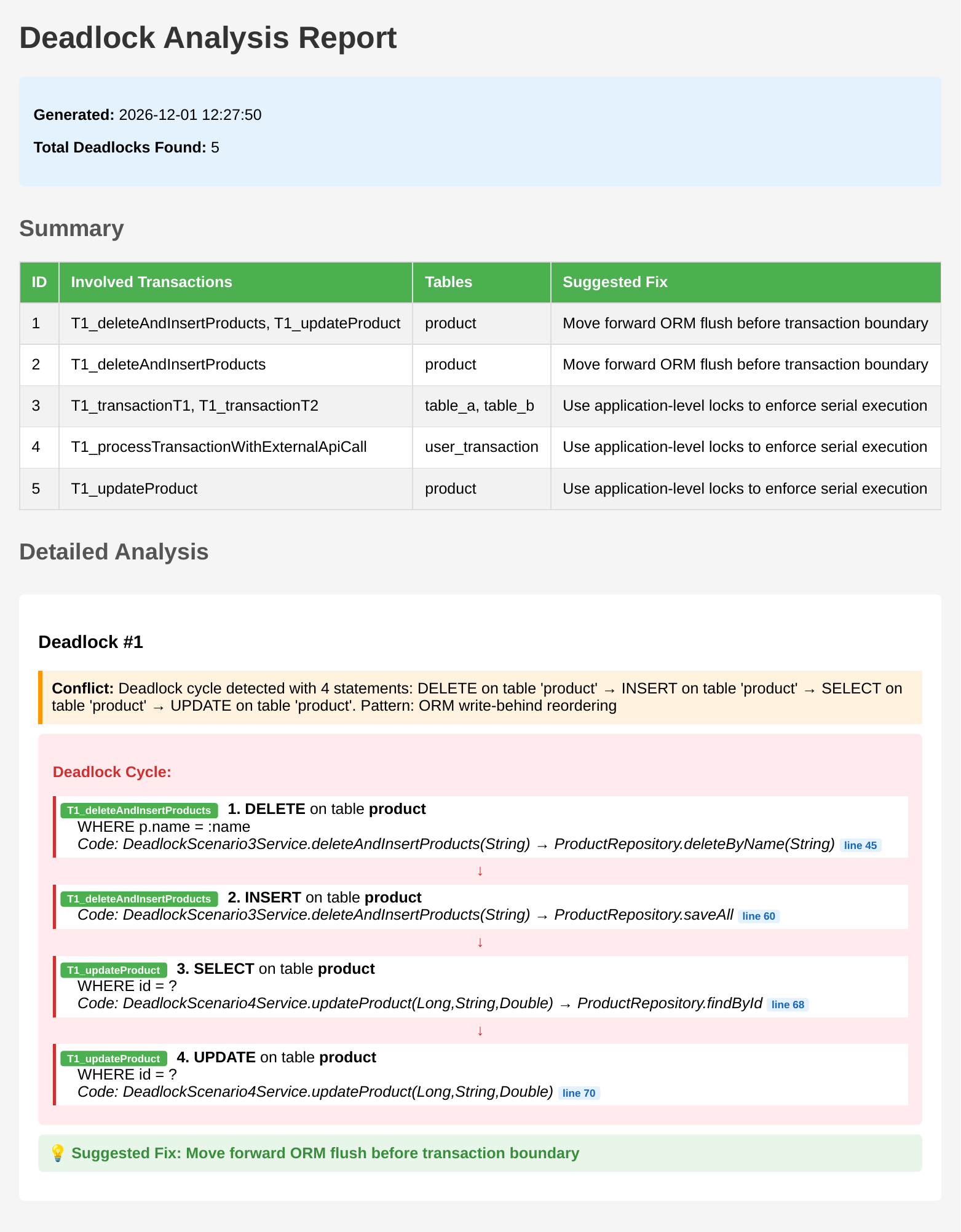}
  \caption{HTML report of \sysName for the playground repository~\cite{playground}. The summary lists each deadlock with its transactions, tables, and suggested fix. Deadlock~\#1 (expanded) shows the \texttt{DELETE}\,$\rightarrow$\,\texttt{INSERT}\,$\rightarrow$\,\texttt{SELECT}\,$\rightarrow$\,\texttt{UPDATE} cycle on \texttt{product}, with the table, source method, and line of each statement. Deadlocks~\#2--\#5 are omitted.}
  \label{fig:html-report}
\end{figure*}

The Docker images bundle their own JDK, JavaParser, ASM\footnote{\url{https://asm.ow2.io}}, and Z3, so the host needs only Docker and Git. ASM generates classes at analysis time so that the query-method parser of Spring Data can traverse entity relationships, and the analyzed application itself is not compiled. On GitHub, a GitHub Actions workflow runs on every push or pull request to \texttt{main}. It pulls the two images, runs them on the checked-out source tree mounted read-only, and publishes the reports. The analyzer exits with code~1 when it finds deadlocks, which fails the check and blocks the pull request. The run summary lists each deadlock with its transactions, conflict pattern, and suggested fix, and the JSON and HTML reports are attached as an artifact (Fig.~\ref{fig:html-report}). For code that cannot be uploaded to a public CI service, the same images run locally with Docker Compose.

\subsection{Experimental Setup}
\label{sec:results-setup}

We evaluated \sysName on four Spring Boot applications that use JPA for persistence.
\begin{itemize}[noitemsep, topsep=3pt, leftmargin=1.2em]
    \item \textbf{BroadleafCommerce~6.0.9-GA}~\cite{broadleafcommerce}, an enterprise e-commerce framework.
    \item \textbf{Shopizer~2.12.0}~\cite{shopizer}, an online shop with a Spring-based storefront.
    \item \textbf{PublicCMS}~\cite{publiccms}, a content management system.
    \item \textbf{The Elm project}, a closed-source Spring Boot monolith of Elm\footnote{\url{https://www.elm.sa}}, a Saudi digital-solutions company.
\end{itemize}
BroadleafCommerce and Shopizer are the two applications of the WeSEER evaluation~\cite{weseericde2023}, which allows a comparison with its published results. PublicCMS is an independent subject, and the Elm project tests \sysName on an industrial codebase with real production workloads. The open-source subjects were analyzed by the GitHub Actions workflow on \texttt{ubuntu-latest} runners. The Elm project cannot be uploaded to a public CI service, so it was analyzed with Docker Compose on a Windows laptop with an Intel Core~Ultra~7 processor and 32\,GB of memory.

For EQ1 and EQ4, we report the number of deadlocks and the \emph{precision}, the ratio of true positives to reports. We classified each report by manual inspection of the involved transactions and statements, assuming \texttt{SERIALIZABLE} isolation as WeSEER does. For the Elm project, we estimate precision on a random sample, since inspecting every report was infeasible. For EQ2, we compare \sysName with two baselines derived from the same transaction model. The \textbf{table-level baseline (B1)} reports every cycle of Step~A1, which corresponds to the coarse hold-and-wait analysis of earlier tools~\cite{redact2013,stepdad2014}, which produced 18{,}384 candidate cycles on the traces of the WeSEER evaluation~\cite{weseericde2023}. The \textbf{no-solver baseline (B2)} adds Step~A2 but omits the SMT check of Step~A3. A B1 candidate that Step~A2 rejects has no hold-and-wait and cannot deadlock, so it counts as a false positive. For EQ3, we compare with WeSEER, the closest prior work. Its public repository\footnote{\url{https://github.com/windybeing/WeSEER-DatabaseDeadlocks}} lists the deadlocks it reported on BroadleafCommerce and Shopizer but not its source code. We asked its authors for the code on January~30, 2026, and again on February~8, 2026, without reply, so we compare the classes of deadlocks that each tool reports on these two applications. To check the BroadleafCommerce reports on a real database, we also \textbf{replayed} each one on MariaDB~10.11 with InnoDB. A script turns the statements of the two transactions into SQL on a table per entity with a primary key, as in the satisfying assignment of Step~A3, where both transactions use the same key. Two connections run the transactions under a forced interleaving in both orders and record whether the database aborts one of them with a deadlock error. We repeat this at \texttt{SERIALIZABLE}, \texttt{REPEATABLE READ}, and \texttt{READ COMMITTED} and, when no deadlock occurs, try every point at which the two transactions can switch. For EQ5, we measure the end-to-end time of the pipeline. We do not measure memory, since both stages run in containers with a fixed resource limit.

Before the real subjects, we validated the pipeline on the playground repository~\cite{playground}, which contains hand-crafted concurrency faults. \sysName reported 5 deadlocks, all true positives (Fig.~\ref{fig:html-report}). They are a point lock-upgrade against a bulk delete-then-insert (\#1), two concurrent bulk delete-then-inserts (\#2), \texttt{UPDATE}s on two tables in opposite orders (\#3), a transaction that holds a row lock across an external API call while a concurrent insert waits (\#4), and two concurrent executions of a point update that each read the row and then try to upgrade the lock (\#5). The playground seeds one scenario for each pattern of Section~\ref{sec:recurring}. \sysName detects P1 (\#4), P2 (\#3), and P3 (\#1, \#2, and \#5), although for P1 it reports the lock cycle and cannot see how long the external call keeps the locks. It does not report P4, because the reading transaction takes only S locks, which cause blocking but no cycle in its lock model, consistent with P4 not manifesting in every run.

\subsection{Results}
\label{sec:results}

\subsubsection{Effectiveness (EQ1)}
\label{sec:results-predlock}

\begin{figure}[htbp]
\centering
\begin{tikzpicture}
\begin{axis}[
    ybar stacked, bar width=14pt,
    width=\linewidth, height=5.0cm,
    ymin=0, ymax=150, 
    ylabel={Reported deadlocks},
    symbolic x coords={Playground,Broadleaf,Shopizer,PublicCMS,Elm sample},
    xtick=data, x tick label style={font=\scriptsize, rotate=15, anchor=north east},
    tick label style={font=\scriptsize}, label style={font=\scriptsize},
    legend style={font=\scriptsize, at={(0.5,1.02)}, anchor=south, draw=none, fill=none, legend columns=2, /tikz/every even column/.append style={column sep=8pt}},
    legend cell align=left, enlarge x limits=0.13,
    nodes near coords, nodes near coords style={font=\tiny},
    point meta=explicit symbolic,
]

\addplot+[fill=predlockblue!80, draw=predlockblue] coordinates
    {(Playground,5)[5] (Broadleaf,113)[113] (Shopizer,0)[] (PublicCMS,17)[17] (Elm sample,34)[34]};
\addplot+[fill=red!45, draw=red!60!black] coordinates
    {(Playground,0)[] (Broadleaf,24)[24] (Shopizer,0)[] (PublicCMS,0)[] (Elm sample,16)[16]};
\legend{True positives, False positives}
\end{axis}
\end{tikzpicture}
\caption{Deadlocks reported by \sysName per subject, split into true and false positives. The Elm bars show a random sample of 50 of its 1{,}717 reports, and Shopizer has none.}
\label{fig:chart-precision}
\end{figure}
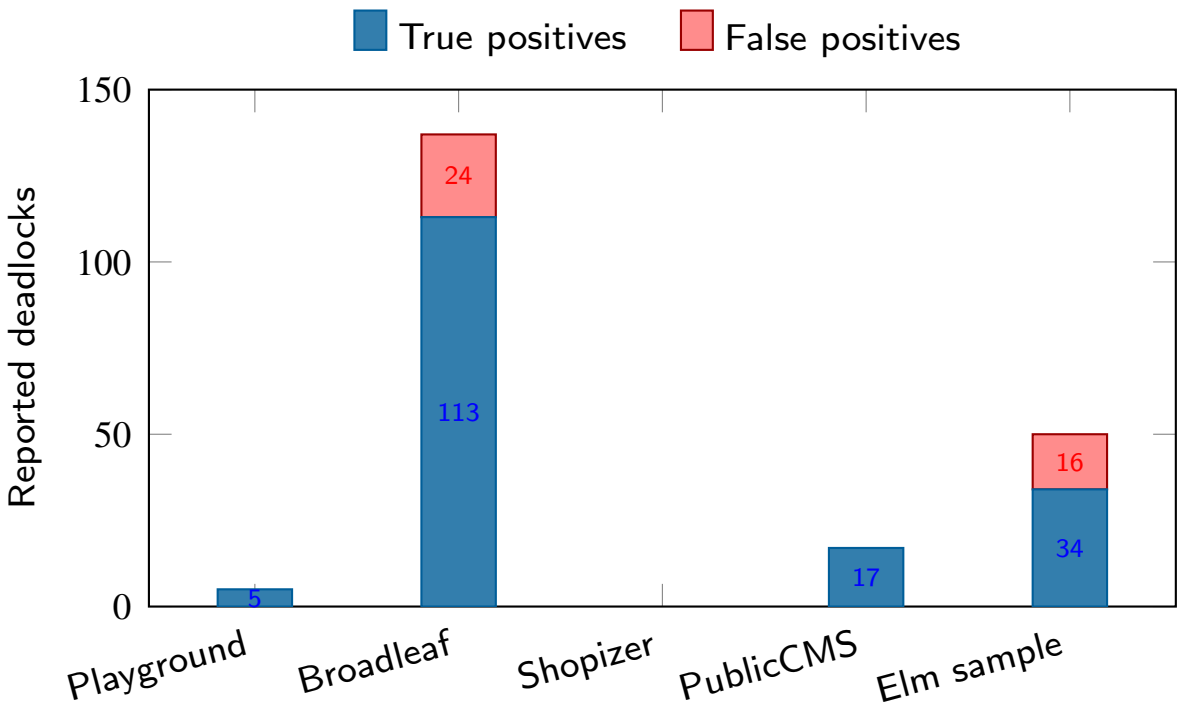

Across the three open-source subjects, \sysName reported 154 deadlocks, of which 130 are true positives, a precision of 84.4\% (Fig.~\ref{fig:chart-precision}).

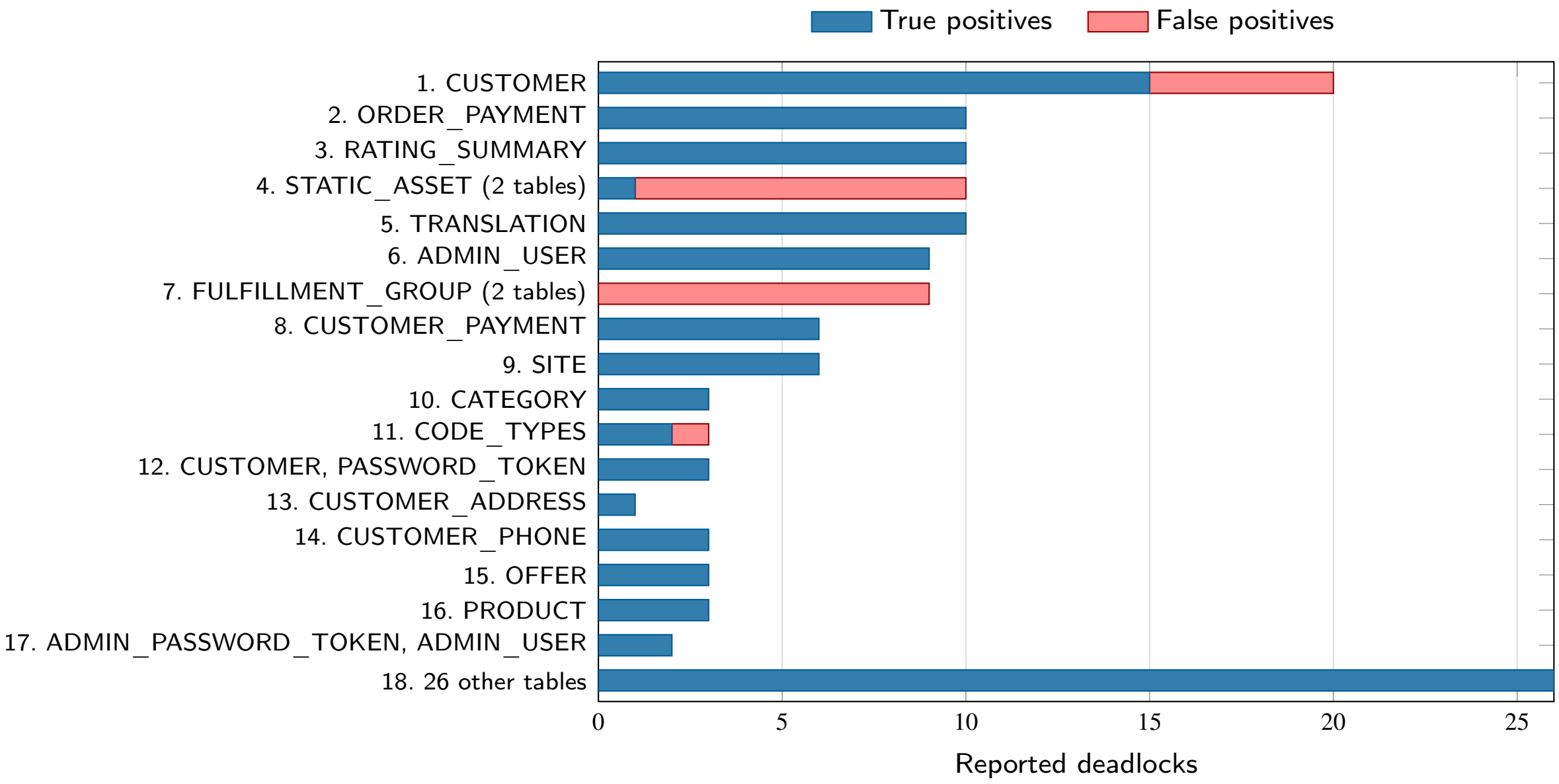
\begin{figure*}[htbp]
\centering
\begin{tikzpicture}
\begin{axis}[
    xbar stacked, bar width=6pt, scale only axis,
    width=0.55\textwidth, height=6.4cm,
    xmin=0, xmax=26, xtick={0,5,10,15,20,25}, xmajorgrids, grid style={gray!25},
    y dir=reverse, ymin=0.4, ymax=18.6,
    ytick={1,...,18}, yticklabels={{1. CUSTOMER},{2. ORDER\_PAYMENT},{3. RATING\_SUMMARY},{4. STATIC\_ASSET (2 tables)},{5. TRANSLATION},{6. ADMIN\_USER},{7. FULFILLMENT\_GROUP (2 tables)},{8. CUSTOMER\_PAYMENT},{9. SITE},{10. CATEGORY},{11. CODE\_TYPES},{12. CUSTOMER, PASSWORD\_TOKEN},{13. CUSTOMER\_ADDRESS},{14. CUSTOMER\_PHONE},{15. OFFER},{16. PRODUCT},{17. ADMIN\_PASSWORD\_TOKEN, ADMIN\_USER},{18. 26 other tables}},
    y tick label style={font=\scriptsize},
    x tick label style={font=\scriptsize},
    xlabel={Reported deadlocks}, xlabel style={font=\footnotesize},
    area legend,
    legend style={font=\footnotesize, at={(0.5,1.02)}, anchor=south, draw=none, fill=none, legend columns=2, /tikz/every even column/.append style={column sep=8pt}},
]
\addplot+[fill=predlockblue!80, draw=predlockblue] coordinates {(15,1) (10,2) (10,3) (1,4) (10,5) (9,6) (0,7) (6,8) (6,9) (3,10) (2,11) (3,12) (1,13) (3,14) (3,15) (3,16) (2,17) (26,18)};
\addplot+[fill=red!45, draw=red!60!black] coordinates {(5,1) (0,2) (0,3) (9,4) (0,5) (0,6) (9,7) (0,8) (0,9) (0,10) (1,11) (0,12) (0,13) (0,14) (0,15) (0,16) (0,17) (0,18)};
\legend{True positives, False positives}
\end{axis}
\end{tikzpicture}
\caption{The 137 deadlocks reported on BroadleafCommerce, grouped by the tables involved. Table names omit the \texttt{BLC\_} prefix, and Appendix~\ref{app:tables} lists the transactions of every group.}
\label{fig:chart-groups}
\end{figure*}

On \textbf{BroadleafCommerce}, the extractor processed 161~entities, 347~relationships, and 146~transactional methods and collected 291~SQL operations from 192~methods. The analyzer reported 137~deadlocks, of which 113 are true positives (precision 82.5\%). Fig.~\ref{fig:chart-groups} groups them by table, and 73 of them involve a method running concurrently with itself. Of the true positives, 109 are lock-upgrade conflicts caused by \texttt{EntityManager.merge}, which loads the row with an implicit \texttt{SELECT} and writes it with an \texttt{UPDATE} at flush. Two concurrent transactions then each hold an S lock on the same row and wait to upgrade it. The other 4 are key-range conflicts, in which one transaction reads a range, such as the password tokens of a customer, while another inserts into it. The true positives span 42 tables, including \texttt{BLC\_CUSTOMER}, \texttt{BLC\_PRODUCT}, and \texttt{BLC\_ORDER\_PAYMENT}. All 24 false positives involve a row that one transaction creates, such as a new fulfillment group (group~7), a new static asset (group~4), or a customer created by \texttt{registerCustomer} (group~1). The other transaction cannot hold a lock on a row that does not exist yet, so the cycle is valid in the SC graph but cannot form.

\textbf{Replay on MariaDB.} Under \texttt{SERIALIZABLE}, 104 of the 137 reports deadlocked with the first interleaving and 14 more with another switch point, 118 in total (86.1\%). Under \texttt{REPEATABLE READ} and \texttt{READ COMMITTED}, none did, because InnoDB takes no S locks for plain reads at these levels. The replay agrees with the manual verdicts on 116 reports. It reproduced 105 of the 113 true positives and none of the 9 fulfillment-group false positives. The 8 true positives it missed are key-range conflicts, which need the range that the reading transaction locks, and merges whose recorded statement order starts with the write, so the first transaction takes an X lock and the second simply waits. The 13 false positives it reproduced rely on a row that one transaction creates, which the replay schema seeds in advance. The replay thus confirms the lock pattern of a report on a real engine, and the manual check remains needed to decide whether the application can reach it.

On \textbf{Shopizer}, \sysName reports no deadlocks. The extractor processed 81~entities and found 8~transactional methods, all in \texttt{ShoppingCartServiceImpl}. Step~A1 found 67 table-level cycles, and Step~A2 rejected all of them, because no transaction holds a lock on one table while it waits on another. Section~\ref{sec:results-weseer} explains why \sysName does not detect WeSEER's five Shopizer deadlocks.

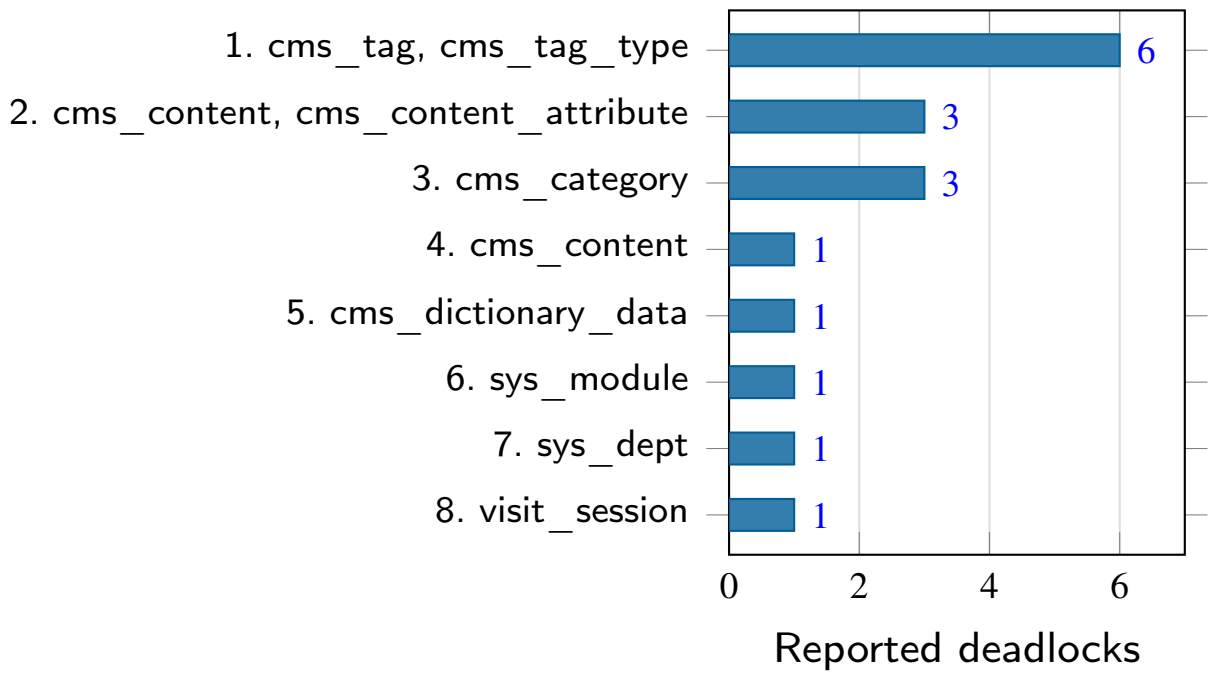
\begin{figure}[htbp]
\centering
\begin{tikzpicture}
\begin{axis}[
    xbar, bar width=6pt, scale only axis,
    width=0.36\columnwidth, height=3.6cm,
    xmin=0, xmax=7, xtick={0,2,4,6}, xmajorgrids, grid style={gray!25},
    y dir=reverse, ymin=0.4, ymax=8.6,
    ytick={1,...,8}, yticklabels={{1. cms\_tag, cms\_tag\_type},{2. cms\_content, cms\_content\_attribute},{3. cms\_category},{4. cms\_content},{5. cms\_dictionary\_data},{6. sys\_module},{7. sys\_dept},{8. visit\_session}},
    y tick label style={font=\scriptsize},
    x tick label style={font=\scriptsize},
    xlabel={Reported deadlocks}, xlabel style={font=\footnotesize},
    nodes near coords, nodes near coords style={font=\scriptsize},
]
\addplot+[fill=predlockblue!80, draw=predlockblue] coordinates {(6,1) (3,2) (3,3) (1,4) (1,5) (1,6) (1,7) (1,8)};
\end{axis}
\end{tikzpicture}
\caption{The 17 deadlocks reported on PublicCMS, all true positives, grouped by the tables involved.}
\label{fig:chart-groups-pcms}
\end{figure}

On \textbf{PublicCMS}, the extractor processed 80~entities and 341~transactional methods and collected 15~SQL operations, since most data access goes through a generic base DAO. The analyzer reported 17~deadlocks, all true positives (Fig.~\ref{fig:chart-groups-pcms}), nine of which involve a method running concurrently with itself. Ten form a cluster on \texttt{cms\_content} and \texttt{cms\_tag}, where methods such as \texttt{CmsTagService.update} and \texttt{\seqsplit{CmsContentService.saveTagAndAttribute}} modify content and tags in opposite orders. The other seven are lock upgrades, in which a method such as \texttt{SysModuleService.updateParentId} reads a set of rows and then updates them. For \texttt{VisitSessionService.save} (group~8), the report points to the branch that saves a new session, whereas the upgrade occurs in the other branch, which updates an existing session. We count it as a true positive because the deadlock exists in that method.

\subsubsection{Comparison with Simpler Baselines (EQ2)}
\label{sec:results-baselines}

\begin{figure*}[htbp]
\centering
\begin{tikzpicture}
\begin{axis}[
    ybar, bar width=9pt,
    width=0.48\textwidth, height=5.0cm,
    ymode=log, ymin=1, ymax=100000, log origin=infty,
    ylabel={Reported candidates (log scale)},
    title={(a) Reported candidates}, title style={font=\footnotesize\bfseries},
    symbolic x coords={Broadleaf,Shopizer,PublicCMS,Elm},
    xtick=data, enlarge x limits=0.18, area legend,
    tick label style={font=\scriptsize}, label style={font=\scriptsize},
    legend style={font=\scriptsize, at={(0.5,-0.2)}, anchor=north, draw=none, fill=none, legend columns=2, /tikz/every even column/.append style={column sep=8pt}},
    nodes near coords, point meta=rawy,
    every node near coord/.append style={black, font=\tiny, /pgf/number format/fixed, /pgf/number format/1000 sep={\mbox{,}}},
]
\addplot+[fill=black!25, draw=black!55] coordinates {(Broadleaf,853) (Shopizer,67) (PublicCMS,3271) (Elm,18733)};
\addlegendentry{B1: table-level}
\addplot+[fill=predlockblue!80, draw=predlockblue] coordinates {(Broadleaf,137) (PublicCMS,17) (Elm,1717)};
\addlegendentry{B2 and \textsf{PredLock}}
\end{axis}
\end{tikzpicture}\hfill
\begin{tikzpicture}
\begin{axis}[
    ybar, bar width=9pt,
    width=0.48\textwidth, height=5.0cm,
    ymin=0, ymax=115,
    ylabel={Precision (\%)},
    title={(b) Precision}, title style={font=\footnotesize\bfseries},
    symbolic x coords={Broadleaf,Shopizer,PublicCMS,Elm},
    xtick=data, enlarge x limits=0.18, area legend,
    tick label style={font=\scriptsize}, label style={font=\scriptsize},
    legend style={font=\scriptsize, at={(0.5,-0.2)}, anchor=north, draw=none, fill=none, legend columns=2, /tikz/every even column/.append style={column sep=8pt}},
    nodes near coords, point meta=explicit symbolic,
    every node near coord/.append style={black, font=\tiny},
]
\addplot+[fill=black!25, draw=black!55] coordinates {(Broadleaf,13.2)[13.2] (Shopizer,0)[0] (PublicCMS,0.5)[0.5] (Elm,6.2)[6.2$^{*}$]};
\addlegendentry{B1: table-level}
\addplot+[fill=predlockblue!80, draw=predlockblue] coordinates {(Broadleaf,82.5)[82.5] (Shopizer,0)[--] (PublicCMS,100)[100] (Elm,68.0)[68.0$^{*}$]};
\addlegendentry{B2 and \textsf{PredLock}}
\end{axis}
\end{tikzpicture}
\caption{Comparison with the table-level baseline (B1) and the no-solver baseline (B2). (a) Candidates per subject, on a log scale that cannot draw the zero of B2 on Shopizer. (b) Precision. B2 and \sysName report the same cycles on every subject. $^{*}$Estimated on a random sample of 50 reports.}
\label{fig:chart-baselines}
\end{figure*}
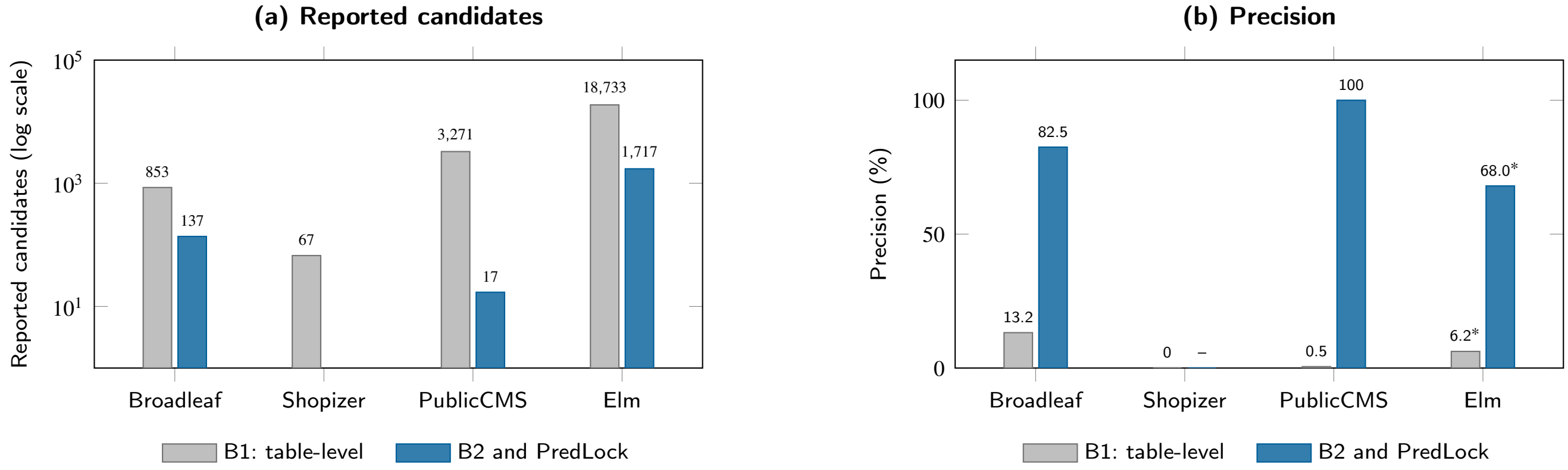

Fig.~\ref{fig:chart-baselines} compares \sysName with the two baselines. The statement-level check of Step~A2 removes 83.9\% of the table-level cycles on BroadleafCommerce (853 to 137), 99.5\% on PublicCMS (3{,}271 to 17), 90.8\% on the Elm project (18{,}733 to 1{,}717), and all 67 on Shopizer. It raises precision from 13.2\% to 82.5\% on BroadleafCommerce, from 0.5\% to 100\% on PublicCMS, and from an estimated 6.2\% to 68.0\% on the Elm project. The SMT check of Step~A3 confirmed every cycle that passed Step~A2, so B2 and \sysName report the same cycles. The extractor currently derives only bounds on each parameter, such as \texttt{sym\_id~>~0}, and such conditions never contradict each other, so Step~A3 needs richer path conditions.

\subsubsection{Complementarity with WeSEER (EQ3)}
\label{sec:results-weseer}

Table~\ref{tab:weseer-comparison} compares \sysName with the published results of WeSEER. The two tools detect largely disjoint classes of deadlocks and share one deadlock on BroadleafCommerce. Every WeSEER deadlock (d1--d13 on BroadleafCommerce, d14--d18 on Shopizer) follows one mechanism. A \texttt{SELECT} issued by \texttt{merge} or by a lazy collection load returns no rows, so MySQL takes a gap lock on a secondary index under serializable isolation, and a concurrent \texttt{INSERT} into that gap closes a cycle. Detecting this class requires knowing at runtime that the result is empty (\emph{isEmpty}~=~true), which WeSEER learns through concolic execution. The true positives of \sysName, in contrast, are almost all conflicts on existing rows, which do not depend on database contents and can be found from the call graph and the ORM semantics alone. The shared deadlock is d1, two concurrent executions of \texttt{registerCustomer}. \sysName reports the \texttt{SELECT} of \texttt{merge} followed by a write on \texttt{BLC\_CUSTOMER}, and in WeSEER's execution this \texttt{SELECT} returns no row and the write is an \texttt{INSERT} into the gap. WeSEER's d10, two executions of \texttt{saveCustomerAddress}, involves a transaction that \sysName also pairs with itself, but for the merge of an existing address, so it is not shared.

\begin{table}[htbp]
\centering
\caption{\sysName and the published results of WeSEER~\cite{weseericde2023}. TP and FP are true and false positives.}
\label{tab:weseer-comparison}
\setlength{\tabcolsep}{3pt}
{\fontsize{8}{9}\selectfont
\begin{tabularx}{\linewidth}{@{}l X c c c@{}}
\toprule
\textbf{Tool} & \textbf{Lock class} & \textbf{Tests} & \textbf{Broadleaf} & \textbf{Shopizer} \\
\midrule
WeSEER & Gap lock (\emph{isEmpty}~=~true), 5 APIs & Yes & 13 & 5 \\
\sysName & Row lock and key range, 146 methods & No & 113 TP, 24 FP & 0 \\
\midrule
Shared & & & 1 (d1) & 0 \\
\bottomrule
\end{tabularx}}
\end{table}

The two tools also cover different code. WeSEER analyzes the transactions that its unit tests execute, five APIs on BroadleafCommerce and four on Shopizer~\cite{weseericde2023}. \sysName analyzes every transactional entry point it identifies, 146 on BroadleafCommerce and 8 on Shopizer, each also paired with itself. Conversely, WeSEER's five Shopizer deadlocks involve \texttt{caculateOrder} and \texttt{process} in \texttt{OrderServiceImpl}, which carry no \texttt{@Transactional} annotation. Their transactions are opened at runtime through Spring proxying of the parent class \texttt{SalesManagerEntityServiceImpl}, so \sysName does not see them as entry points.


\subsubsection{Industrial Applicability (EQ4)}
\label{sec:results-elm}

The Elm project is a Spring Boot monolith much larger than the open-source subjects, with 252 entities, 386 relationships, 543 transactional methods, and 1{,}141 SQL operations. The extractor built the transaction model in under one minute. Step~A1 enumerated 18{,}733 cycles, Step~A2 reduced them to 1{,}717, and Step~A3 kept all of them. Of these, 197 pair a method with itself.

Production deadlock logs were not available, and inspecting every report was infeasible, so we reviewed a random sample of 50 reports drawn with a fixed seed. Of these, 34 are true positives, a precision of 68.0\% (95\% Wilson interval 54--79\%). In 29 of them, the transactions read or update existing rows and then update rows that the other has locked, mostly on core business tables. In the other 5, one transaction inserts into a key range that the other has read, as in a find-or-create of reference data. Ten of the 34 involve scheduled jobs interacting with user-facing services or with each other. We shared the 34 true positives with Elm's developers, who welcomed the findings and planned to address them. The false positives follow few causes. Twelve of the 16 close their cycle only through two \texttt{INSERT}s of new rows into a history or auditing table that no transaction in the cycle reads. Two inserts of distinct new rows never wait for each other, so the cycle cannot form. In 3 others, the inserted row lies outside the range that the other transaction locks, and in the last one only one transaction holds a lock on the shared row. The first cause can be recognized statically. Step~A2 could ignore conflicts between two \texttt{INSERT}s on a table that no statement of the cycle reads, which would remove 12 of the 16.


\subsubsection{Efficiency (EQ5)}
\label{sec:results-runtime}

For the open-source subjects, we measure the total duration of the GitHub Actions workflow, including runner provisioning, image pull, checkout, both stages, and report rendering. For the Elm project, we measure the Docker Compose run, including the cached image pull and both stages. The pipeline took 101 seconds on BroadleafCommerce, 46 on Shopizer, 62 on PublicCMS, and 158 on the Elm project. WeSEER's paper does not report its analysis time~\cite{weseericde2023}, so we do not compare runtimes.


\subsection{Discussion}
\label{sec:discussion}

The false positives on both BroadleafCommerce and the Elm project come from the same source. The SC-graph check reasons about tables, statement order, and lock modes rather than the rows that are actually touched, so transactions that create new rows form valid cycles that cannot deadlock. Encoding row identity and insert semantics in the formulas of Step~A3 could remove them. EQ3 also shows that static and dynamic analysis find different deadlocks. \sysName needs no tests and covers every transaction it identifies, whereas WeSEER observes runtime results but only on the paths its tests execute. In practice, \sysName can serve as an inexpensive gate on every change and a dynamic tool as a deeper validator.

\sysName has several \textbf{limitations}. It finds transaction boundaries from annotations and misses transactions opened only through runtime proxying, as in Shopizer. It cannot know whether a query returns no rows, which decides whether a gap lock is taken, so it finds only one (d1) of WeSEER's gap-lock deadlocks. It recognizes a new entity only when the entity is created with \texttt{new} or a factory method in the same method, or passed in as a parameter, and treats other saved entities as existing rows, which causes the BroadleafCommerce false positives. When a DAO receives an entity only through a generic type, it infers the table from the DAO class name. Finally, Step~A1 considers cycles of at most two transactions, so deadlocks that need three or more transactions are not reported.

We see three \textbf{threats to validity}. For internal validity, the manual classification may contain errors. An LLM assistant (Claude) first proposed verdicts from the reports and, for the open-source subjects, their source code, and the authors then reviewed every verdict. The verdicts also assume \texttt{SERIALIZABLE} isolation, under which the lock-upgrade true positives manifest, so the reported precision applies to applications that run at this level. For the Elm project, the sample classification does not separate lock-upgrade from lock-ordering deadlocks, so we cannot tell how many of its true positives remain under weaker levels. The replay on MariaDB covers only BroadleafCommerce and uses a generic schema, so it confirms lock patterns rather than application behavior. We measure precision but not recall, since no complete ground truth exists, and the playground repository offers only a limited check of recall. For external validity, the four subjects use Spring Boot and JPA, and the results may not generalize to other frameworks. For construct validity, the Elm precision is estimated from a sample, and the comparison with WeSEER relies on its published results, as its code is not available.

\begin{table*}[htbp]
\centering
\caption{Deadlock detection and prevention approaches, grouped and shaded by research community, namely \textcolor{commDBtext}{\textbf{database systems}}, \textcolor{commPLtext}{\textbf{compilers and program analysis}}, and \textcolor{commSEtext}{\textbf{software engineering}}. The last row is \sysName.}
\label{tab:comparison}
\renewcommand{\arraystretch}{1.12}
\setlength{\tabcolsep}{4pt}
{\fontsize{8}{9}\selectfont
\begin{tabularx}{\textwidth}{@{}c >{\raggedright\arraybackslash}p{3.3cm} >{\raggedright\arraybackslash}p{2.5cm} >{\raggedright\arraybackslash}p{2.6cm} >{\raggedright\arraybackslash}X@{}}
\toprule
& \textbf{Tool / Approach} & \textbf{Analysis Type} & \textbf{Target Level} & \textbf{Focus and limitation} \\
\midrule
\rowcolor{commDB} & \textsf{Distributed Prevention}~\citep{distributedprevention1993} & Prevention-based (static) & Transaction-level & Prevents deadlocks by pre-declared ordering; not adaptive. \\
\rowcolor{commDB} & \textsf{Soft-Computing Framework}~\citep{softcomputing2015} & Adaptive heuristic & Transaction-level & Fuzzy resolution policy; no code-level view. \\
\rowcolor{commDB} & \textsf{REDACT}~\citep{redact2013} & Hybrid (static + runtime) & SQL execution & Monitors hold-and-wait cycles; needs runtime traces. \\
\rowcolor{commDB} & \textsf{HAWK}~\citep{hawkvldb2025} & Dynamic detection & Workload / cluster-level & Partitions detection by SCC-cut; no application view. \\
\rowcolor{commDB} \multirow{-5}{*}{\rotatebox[origin=c]{90}{\textcolor{commDBtext}{\textbf{Database}}}} & \textsf{TXSQL}~\citep{txsqlsigmod2025} & Runtime optimization & Hotspot transactions & Serializes hotspot transactions; runtime only. \\
\midrule
\rowcolor{commPL} & \citet{naik2009deadlock} & Static & Code-level (Java locks) & Lock-order cycles among threads; no database locks. \\
\rowcolor{commPL} & \textsf{Peahen}~\citep{peahenfse2022} & Static & Code-level (lock graphs) & Precise via SMT; ignores SQL and ORM. \\
\rowcolor{commPL} & \textsf{STEPDAD}~\citep{stepdad2014} & Testing-based (systematic) & Code / transaction interleavings & Reproduces deadlocks; not predictive. \\
\rowcolor{commPL} & \textsf{WeSEER}~\citep{weseericde2023} & Hybrid (concolic) & ORM-based Java apps & Row-level conflicts; relies on unit tests. \\
\rowcolor{commPL} \multirow{-5}{*}{\rotatebox[origin=c]{90}{\textcolor{commPLtext}{\textbf{Compilers}}}} & \textsf{Augur}~\citep{geng2026augur} & Dynamic (SMT-based prediction) & Application--DB boundary (SQL traces) & Serializability violations; needs executions. \\
\midrule
\rowcolor{commSE} & \textsf{SQLCheck}~\citep{sqlcheck2020} & Static (rule-based) & SQL anti-patterns & Query smells; no concurrency. \\
\rowcolor{commSE} & \citet{chen2014orm} & Static (+ impact ranking) & ORM code & ORM performance anti-patterns; no locks. \\
\rowcolor{commSE} \multirow{-3}{*}{\rotatebox[origin=c]{90}{\textcolor{commSEtext}{\textbf{SE}}}} & \textsf{SonarQube} & Static (CI integration) & Source code / queries & Inefficient SQL; no transactions. \\
\midrule
\rotatebox[origin=c]{90}{\textbf{Ours}} & \textbf{\sysName} & \textbf{Static (source-level + SMT-based)} & \textbf{Application-level (ORM + SQL)} & \textbf{Reconstructs transactions and their SQL from ORM code and detects statement-level lock cycles in CI/CD.} \\
\bottomrule
\end{tabularx}
}
\end{table*}

\section{Related Work}
\label{sec:relatedwork}

Deadlocks have been studied by the database systems, program analysis, and software engineering communities, each from its own perspective (Table~\ref{tab:comparison}).

The \textbf{database community} detects and resolves deadlocks inside the DBMS. Early distributed databases prevented deadlocks with precedence graphs that coordinate lock acquisition across sites~\cite{distributedprevention1993}, and later work chose resolution policies with fuzzy rules on transaction similarity and criticality~\cite{softcomputing2015}. HAWK~\cite{hawkvldb2025} partitions workloads into independent detection zones with a strongly-connected-component cut, and TXSQL~\cite{txsqlsigmod2025} serializes conflicting hotspot transactions with queue and group locking, achieving up to 6.5$\times$ higher throughput. These systems act at runtime and cannot see transaction boundaries or ORM-generated SQL in the application, so they cannot predict deadlocks that originate in application code. The same community has also shown that ORM applications often bypass database concurrency control. \citet{bailis2015feral} found that Rails applications rely mostly on unsafe application-level (\emph{feral}) mechanisms instead of transactions, ACIDRain~\cite{warszawski2017acidrain} exploited concurrency anomalies in web applications from their SQL logs, and IsoDiff~\cite{journals/pvldb/GanRRB020} helps developers debug anomalies of weak isolation from observed executions. With studies of ad hoc transactions~\cite{wang2024adhoc,cheng2023developer}, this work shows that correct concurrent access depends on how transactions are structured in application code, the level at which \sysName works, but targets integrity and isolation anomalies, not deadlocks.

The \textbf{program analysis community} finds deadlocks in code before execution. \citet{naik2009deadlock} combine several static analyses, each approximating a necessary condition of a deadlock, to find lock-order cycles among Java threads. \citet{giebas2021concurrency} detect deadlocks together with other concurrency errors from a model of multithreaded code, and \citet{duo2020deadlock} prevent deadlocks with Petri-net control policies. Peahen~\cite{peahenfse2022} refines a context-insensitive lock graph and checks the path feasibility of each cycle with an SMT solver~\cite{smt2020fast}, which removes up to 90\% of false positives. These detectors reason about in-memory locks rather than locks inside the DBMS. For database applications, REDACT~\cite{redact2013} combines static analysis with runtime monitoring of hold-and-wait cycles, and STEPDAD~\cite{stepdad2014} generates targeted interleavings that reproduce deadlocks. Both require the SQL of each transaction. WeSEER~\cite{weseericde2023} runs concolic execution of unit tests on ORM-based Java applications and uses SMT solving to find row-level lock conflicts, and fixing its deadlocks improved throughput by up to 39.5$\times$. Augur~\cite{geng2026augur} uses SMT constraints over observed SQL traces to predict violations of serializability. Both need executions, and Augur targets isolation anomalies rather than deadlocks. \sysName replaces the executions with static extraction, which covers transactions that tests do not reach.

The \textbf{software engineering community} improves the quality of data-access code. Developers often refactor data-access classes but rarely fix data-access smells~\cite{refactor2022}. SQLCheck~\cite{sqlcheck2020} detects and ranks SQL anti-patterns, and \citet{chen2014orm,journals/tse/ChenSJHNF16} detect performance anti-patterns and redundant data accesses in ORM code. Other work statically recovers the SQL that JDBC, Hibernate, and JPA code sends to the database~\cite{conf/caise/MeuriceNC16} and locates where JPA-generated queries originate~\cite{journals/tse/LiuC23}. Steps E1--E3 of \sysName build on this line of work, which does not model transactions or locks. Static analyzers such as SonarQube\footnote{\url{https://www.sonarsource.com/products/sonarqube/}} run in CI pipelines on every change, which is where developers use them most~\cite{distefano2019infer,conf/msr/ZampettiSOCP17,conf/wcre/VassalloPPPZG18,shahin2017cicd}, but general rule sets miss many defect classes~\cite{journals/access/AlqaradaghiK24}. None of these tools models how application logic interacts with database locking. \sysName fills this gap with a dedicated static analysis of ORM code in CI/CD.

\section{Conclusions and Future Work}
\label{sec:conclusion}

We presented \sysName, a static framework that predicts database deadlocks in ORM-based applications as a step of the CI/CD pipeline. It reconstructs the transactions of an application and their SQL from source code and checks their lock orders with an SC graph and an SMT solver, without running the application, its tests, or a database. On three open-source Spring applications, it found mostly lock-upgrade and lock-ordering deadlocks that complement the gap-lock deadlocks of WeSEER~\cite{weseericde2023}, and a replay on MariaDB reproduced 86.1\% of its BroadleafCommerce reports as real deadlocks under \texttt{SERIALIZABLE} isolation. On an industrial monolith from Elm, it found deadlock risks that we shared with its developers. Its runtime of under 3 minutes shows that static deadlock prediction is practical as a pre-merge gate.

In future work, we plan to use the isolation level that Step~E2 already records, so that \sysName also models weaker levels such as \texttt{READ COMMITTED}, and to recognize transactions opened through framework proxying, which would close the gap on Shopizer. We also plan to ignore conflicts between inserts of new rows into tables that no statement of a cycle reads, which would remove most false positives in the Elm sample, to derive richer path conditions so that the SMT check can reject more cycles, and to run the replay automatically in the pipeline as an optional check on each report. Further directions are support for other persistence frameworks, such as MyBatis and jOOQ, and for other languages, lightweight runtime feedback to cover the gap-lock path (\emph{isEmpty}~=~true), validation against production deadlock logs~\cite{ms_deadlock}, and ranking of reports by severity (critical, high, medium, or low), using signals such as reachability from public endpoints, scheduled versus user-facing access, and table cardinality, so that reviewers can triage large result sets.

\section*{Acknowledgment}
The authors used Claude (Anthropic) to assist  with restructuring text in Sections~\ref{sec:intro}, \ref{sec:background}, and~\ref{sec:evaluation}, to propose initial true- or false-positive verdicts for the reported deadlocks, which the authors then reviewed, and to produce the code for Fig.~\ref{fig:predlock_concept_arch} and the result charts (Figs.~\ref{fig:chart-precision}--\ref{fig:chart-baselines}) from the authors' data. All research ideas, the design and implementation of \textbf{\sysName}, the experiments, and the results are the authors' own and take full responsibility for the article.

\appendix
\section{Full lists of detected deadlocks}
\label{app:tables}

Tables~\ref{tab:broadleaf-results} and~\ref{tab:publiccms-results} list the transactions of every group of Figs.~\ref{fig:chart-groups} and~\ref{fig:chart-groups-pcms}. In both tables, Rep.\ is the number of reports, Self the number in which a method runs concurrently with itself, and TP and FP the numbers of true and false positives.

\begin{table*}[!htbp]
\centering
\caption{Deadlocks on BroadleafCommerce~6.0.9-GA, grouped by the tables involved.}
\label{tab:broadleaf-results}
\renewcommand{\arraystretch}{1.0}
\setlength{\tabcolsep}{4pt}
{\fontsize{7}{8}\selectfont
\resizebox{\textwidth}{!}{%
\begin{tabular}{p{0.4cm}>{\raggedright\arraybackslash}p{5.6cm}>{\raggedright\arraybackslash}p{7.6cm}>{\raggedleft\arraybackslash}p{0.7cm}>{\raggedleft\arraybackslash}p{0.7cm}>{\raggedleft\arraybackslash}p{0.6cm}>{\raggedleft\arraybackslash}p{0.6cm}}
\toprule
\textbf{\#} & \textbf{Table(s)} & \textbf{Transactions} & \textbf{Rep.} & \textbf{Self} & \textbf{TP} & \textbf{FP} \\
\midrule
1  & BLC\_CUSTOMER & CustomerServiceImpl.saveCustomer (two overloads), registerCustomer, CustomerServiceImpl.changePassword, resetPassword, CustomerServiceImpl.resetPasswordUsingToken & 20 & 5 & 15 & 5 \\
2  & BLC\_ORDER\_PAYMENT & removeAllPaymentsFromOrder, removePaymentsFromOrder, removePaymentFromOrder, OrderPaymentServiceImpl.save & 10 & 4 & 10 & 0 \\
3  & BLC\_RATING\_SUMMARY & deleteRatingSummary, rateItem, saveRatingSummary, reviewItem & 10 & 4 & 10 & 0 \\
4  & BLC\_STATIC\_ASSET, BLC\_IMG\_STATIC\_ASSET & createStaticAssetFromFile, createStaticAsset, addStaticAsset, updateStaticAsset & 10 & 4 & 1 & 9 \\
5  & BLC\_TRANSLATION & TranslationServiceImpl.save, update, deleteTranslationById & 10 & 4 & 10 & 0 \\
6  & BLC\_ADMIN\_USER & saveAdminUser, AdminSecurityServiceImpl.changePassword, AdminSecurityServiceImpl.resetPasswordUsingToken & 9 & 3 & 9 & 0 \\
7  & BLC\_FULFILLMENT\_GROUP, BLC\_FULFILLMENT\_GROUP\_ITEM & FulfillmentGroupServiceImpl.save, addFulfillmentGroupToOrder, matchFulfillmentGroupsToMultishipOptions, collapseToOneShippableFulfillmentGroup & 9 & 4 & 0 & 9 \\
8  & BLC\_CUSTOMER\_PAYMENT & saveCustomerPayment, setAsDefaultPayment, clearDefaultPaymentStatus & 6 & 3 & 6 & 0 \\
9  & BLC\_SITE & SiteServiceImpl.save, saveAndReturnNonPersisted, saveAndReturnPersisted & 6 & 3 & 6 & 0 \\
10 & BLC\_CATEGORY & saveCategory, removeCategory & 3 & 2 & 3 & 0 \\
11 & BLC\_CODE\_TYPES & CodeTypeServiceImpl.save, deleteCodeType & 3 & 2 & 2 & 1 \\
12 & BLC\_CUSTOMER,\newline BLC\_CUSTOMER\_PASSWORD\_TOKEN & sendForgotPasswordNotification, sendForcedPasswordChangeNotification, CustomerServiceImpl.resetPasswordUsingToken & 3 & 1 & 3 & 0 \\
13 & BLC\_CUSTOMER\_ADDRESS & saveCustomerAddress & 1 & 1 & 1 & 0 \\
14 & BLC\_CUSTOMER\_PHONE & saveCustomerPhone, makeCustomerPhoneDefault & 3 & 2 & 3 & 0 \\
15 & BLC\_OFFER & OfferServiceImpl.save, saveOfferCode & 3 & 2 & 3 & 0 \\
16 & BLC\_PRODUCT & saveProduct, removeProduct & 3 & 2 & 3 & 0 \\
17 & BLC\_ADMIN\_PASSWORD\_TOKEN, BLC\_ADMIN\_USER & sendResetPasswordNotification, AdminSecurityServiceImpl.resetPasswordUsingToken & 2 & 1 & 2 & 0 \\
18 & 26 other tables, one each (e.g., BLC\_ORDER, BLC\_SKU, BLC\_CATALOG, BLC\_ISO\_COUNTRY) & One save method per table running concurrently with itself (e.g., saveSku, saveSkuFee, savePageTemplate, SiteServiceImpl.save) & 26 & 26 & 26 & 0 \\
\midrule
   & \textbf{Total} & & \textbf{137} & \textbf{73} & \textbf{113} & \textbf{24} \\
\bottomrule
\end{tabular}%
}
}
\end{table*}

\begin{table*}[!htbp]
\centering
\caption{Deadlocks on PublicCMS, grouped by the tables involved, all true positives. \texttt{saveTagAndAttribute} in group~1 belongs to \texttt{CmsContentService}.}
\label{tab:publiccms-results}
\renewcommand{\arraystretch}{1.0}
\setlength{\tabcolsep}{5pt}
{\fontsize{7}{8}\selectfont
\resizebox{\textwidth}{!}{%
\begin{tabular}{@{}p{0.4cm}>{\raggedright\arraybackslash}p{4.2cm}>{\raggedright\arraybackslash}p{8.6cm}>{\raggedleft\arraybackslash}p{0.7cm}>{\raggedleft\arraybackslash}p{0.7cm}>{\raggedleft\arraybackslash}p{0.6cm}@{}}
\toprule
\textbf{\#} & \textbf{Table(s)} & \textbf{Transactions} & \textbf{Rep.} & \textbf{Self} \\
\midrule
1 & cms\_tag, cms\_tag\_type & CmsTagService.update, CmsTagService.save, CmsTagService.delete, saveTagAndAttribute & 6 & 2 \\
2 & cms\_content,\newline cms\_content\_attribute & initContent, dealAttribute, rebuildSearchText & 3 & 0 \\
3 & cms\_category & CmsCategoryService.saveTagAndAttribute, CmsCategoryService.delete & 3 & 2 \\
4 & cms\_content & CmsContentService.updateQuote & 1 & 1 \\
5 & cms\_dictionary\_data & CmsDictionaryDataService.update & 1 & 1 \\
6 & sys\_module & SysModuleService.updateParentId & 1 & 1 \\
7 & sys\_dept & SysDeptService.delete & 1 & 1 \\
8 & visit\_session & VisitSessionService.save & 1 & 1 \\
\midrule
  & \textbf{Total} & & \textbf{17} & \textbf{9} \\
\bottomrule
\end{tabular}%
}
}
\end{table*}

\bibliographystyle{cas-model2-names}
\bibliography{references}

%

\end{document}